\documentclass[a4paper,fleqn]{cas-sc}

\usepackage[numbers,sort&compress]{natbib}
\usepackage{float}
\usepackage{textcomp}
\usepackage{longtable}
\usepackage{flafter}
\usepackage{adjustbox}
\usepackage{tabularx}
\usepackage{caption}
\usepackage{afterpage}
\usepackage{url}
\graphicspath{{figures/}}

\ExplSyntaxOn
\cs_gset:Npn \__first_footerline:
  { \group_begin: \small \sffamily \__short_authors: \group_end: }
\ExplSyntaxOff
\RenewDocumentCommand{\printorcid}{}{}

\begin{document}
\let\WriteBookmarks\relax
\shorttitle{Urban Heat, Urban Sales}
\shortauthors{N. Kim, K. Jang et~al.}

\title[mode=title]{Urban Heat, Urban Sales: Understanding Neighborhood Retail Sensitivity to Extreme Heat in Seoul, South Korea}

\author[1]{Namwoo Kim}
\fnmark[1]
\author[2]{Keonhee Jang}
\fnmark[1]
\author[1]{Yixin Zhang}
\author[2]{Minwoo Jeong}
\author[1]{Juneyoung Ro}
\author[1]{Youngjun Park}
\fnmark[2]
\author[1]{Seokwoo Yun}
\fnmark[3]
\author[3]{Seoltae Ko}
\author[4]{Yoonjin Yoon}
\cormark[1]

\affiliation[1]{organization={KAIST Urban AI Institute, Korea Advanced Institute of Science and Technology (KAIST)}, addressline={291 Daehak-ro, Yuseong-gu}, city={Daejeon}, postcode={34141}, country={South Korea}}
\affiliation[2]{organization={KAIST Urban AI Institute, Graduate School of Data Science, Korea Advanced Institute of Science and Technology (KAIST)}, addressline={291 Daehak-ro, Yuseong-gu}, city={Daejeon}, postcode={34141}, country={South Korea}}
\affiliation[3]{organization={Seoul AI Foundation}, addressline={31 Maebongsan-ro, Mapo-gu}, city={Seoul}, postcode={03909}, country={South Korea}}
\affiliation[4]{organization={KAIST Urban AI Institute, Department of Civil and Environmental Engineering, Korea Advanced Institute of Science and Technology (KAIST)}, addressline={291 Daehak-ro, Yuseong-gu}, city={Daejeon}, postcode={34141}, country={South Korea}}

\cortext[1]{Corresponding author. Email: yoonjin@spacetime.kaist.ac.kr}
\fntext[1]{These authors contributed equally to this work.}
\fntext[2]{Present address: Ar-ge Inc., 408-1 Bongcheon-ro, Gwanak-gu, Seoul 08757, South Korea}
\fntext[3]{Present address: BrightonAI, 71 Eagle Street, Brisbane City, QLD 4000, Australia}

\begin{abstract}
Extreme heat changes where people go and how much they spend, yet cities rarely observe how local economic activity responds to heat. We use daily credit-card transaction records for 422 Administrative Neighborhoods (\textit{dong}) in Seoul, South Korea, to construct a Retail Heat Sensitivity Index (RHSI) that compares average daily retail spending on extreme heat days with that on mild days. Retail spending was lower on extreme heat days in about 80\% of neighborhoods and higher in the remaining 20\%. A gradient-boosted model relating RHSI to 25 neighborhood features (cross-validated $R^2 = 0.31$) identifies the change in daytime population on extreme heat days as the strongest correlate, followed by the ratio of daytime to nighttime population. Clustering neighborhoods by their SHapley Additive exPlanations (SHAP) attribution profiles yields four archetypes. These are Imported-Demand Heat-Sensitive (mean RHSI $-0.20$), Mixed-Commercial ($-0.05$), Embedded-Demand Residential ($-0.03$), and Large-Format Retail ($+0.11$) Neighborhoods. Imported-Demand neighborhoods draw the largest daytime inflow, lose the most daytime population on extreme heat days, and record the largest declines in spending. Embedded-Demand neighborhoods rely on nearby residents, and their spending changes little even though their shares of elderly and low-income residents exceed the citywide average. This study suggests that retail heat sensitivity relates more closely to where demand comes from than to land use, and that it does not simply follow the share of elderly or low-income residents. Heat adaptation planning for local commerce may therefore need to consider the origin of retail demand alongside land use and resident vulnerability.
\end{abstract}

\begin{keywords}
Extreme heat \sep Retail heat sensitivity \sep Daily transaction data \sep Urban analytics \sep Explainable machine learning \sep SHAP \sep Demand structure 
\end{keywords}

\maketitle

\section{Introduction}
\label{sec:introduction}
Extreme heat has become one of the most pressing environmental stressors for cities. Heat waves have grown more frequent, more intense, and longer \citep{perkins}, and they are projected to intensify further \citep{ipcc}. Cities are especially exposed because built surfaces, sparse vegetation, and human activity raise urban temperatures above those of their surroundings \citep{oke, zhang2026lcz}. Studies of urban heat have mostly examined its effects on mortality, electricity demand, and labor productivity \citep{masselot2023, auffhammer2017, kjellstrom, zhao2021labor}, and they have shown that heat-related health risks differ from one neighborhood to another \citep{Harlan2006, reid2009mapping}. Heat also affects local economies, since shops and restaurants rely on where people go and how long they stay, and people change both on hot days. Yet municipal heat plans rarely frame heat in economic terms \citep{turner2022cities, meerow2022planning}, and heat risk assessments in Seoul have been built around health outcomes such as heat-related illness and mortality \citep{janicke2019seoul, yoo2023diurnal}. As a result, we know little about how local economic activity responds to heat or whether that response differs across neighborhoods as health risks do.

Economic studies of heat first examined whole countries and industries \citep{DellJonesOlken2012, burke2015, addoum2023temperature} and have more recently turned to everyday spending in cities. People make fewer trips and spend more time at home on hot days \citep{graffzivin2014, batur2024heat}, and card transaction records show that spending on very hot days is lower in China and South Korea \citep{lai2022adaptation, sun2026weather}. Within the day, spending falls most in the afternoon \citep{seijas2026}, and in Seoul some of it shifts to online channels \citep{yu2026consumer}. Heat does not reduce spending everywhere, however, and in Seoul monthly sales at brick-and-mortar stores rose on average with each additional day above 35\textdegree C, which the authors attribute to people seeking air-conditioned spaces \citep{yoo2024thermalcomfort}. During the 2018 heat wave, commercial areas with a more complex mix of businesses also appeared to keep more of their visitors \citep{choi2025population}.

These studies have not shown how the response to heat differs among the neighborhoods of a single city. In a citywide total, declines in some neighborhoods can be offset by gains in others and so remain hidden. Even studies with neighborhood-level data have estimated average effects. Yoo et al. \citep{yoo2024thermalcomfort} controlled for differences between neighborhoods with fixed effects, and Yu et al. \citep{yu2026consumer} focused on product categories and payment channels, using subway ridership only as a control. It is therefore unclear how much neighborhoods differ in the way their retail spending changes on hot days, and whether these differences simply reflect changes in how many people are present. Spending generally rises and falls with the number of people in an area \citep{PerdikakiKesavanSwaminathan2012, TrasbergSoundararajCheshire2021}, yet two neighborhoods that lose a similar share of their daytime population could still see different changes in spending, depending on who shops there and what kinds of stores they contain.

Earlier research gives reasons to expect both factors to matter. Who shops in a neighborhood matters because some retail areas draw commuters and visitors from elsewhere, whereas others mainly serve nearby residents \citep{dps2016}, and areas that depend on visitors tend to suffer more when a shock discourages travel \citep{hill2022}. In Seoul, for example, mobility and retail spending fell more in neighborhoods with many shops clustered together and less in densely residential neighborhoods after COVID-19 cases were publicly disclosed \citep{lee2022public}. We refer to demand from visitors and from residents as imported and embedded demand, respectively. The kind of stores matters for a different reason, since heat, unlike a contagious disease, makes air-conditioned indoor spaces a refuge rather than a risk. Large indoor stores may therefore keep or even gain spending while people travel less, which is consistent with the thermal comfort explanation offered for rising store sales in Seoul \citep{yoo2024thermalcomfort}. To examine both factors, we use two baseline characteristics that describe each neighborhood independently of hot days. One is the ratio of daytime to nighttime population, and the other is the mix and format of its stores. We compare these characteristics with the change in daytime population on extreme heat days. Because card records do not reveal where customers live, we treat imported and embedded demand, as well as indoor cooling and access by car, as interpretations of observed patterns rather than as measured mechanisms.

We study 422 Administrative Neighborhoods (\textit{dong}) in the 25 Administrative Districts (\textit{gu}) of Seoul, South Korea, a dense city whose neighborhoods differ widely in land use, population, and retail structure. Using daily credit-card transactions provided by the Seoul AI Foundation, we construct a Retail Heat Sensitivity Index (RHSI) that compares each neighborhood's average daily retail spending on extreme heat days with that on mild days. Population estimates derived from mobile phone data show how its daytime population changes on the same days. We relate RHSI to population and urban characteristics using gradient-boosted trees interpreted with SHapley Additive exPlanations (SHAP). We then group neighborhoods that the model explains in similar ways into exploratory archetypes.

The study addresses three research questions.

\begin{quote}
\textbf{RQ1.} How do retail spending responses to extreme heat vary across Seoul's neighborhoods?

\textbf{RQ2.} How are these responses associated with baseline population structure, the observed population response, and retail and other urban characteristics?

\textbf{RQ3.} Under what neighborhood conditions do population and spending responses diverge, and what do these patterns suggest about local economic sensitivity to heat?
\end{quote}

The study makes three contributions. It measures the retail response to extreme heat in every neighborhood of a city, including responses in opposite directions that a citywide total would conceal. It examines population and spending responses together and identifies which population and retail characteristics are most closely associated with differences between neighborhoods. Finally, it identifies the conditions under which spending departs from population change and relates these patterns to heat adaptation planning alongside existing health-based assessments.

\section{Related Work}
\label{sec:related_work}
\subsection{Heat and Urban Retail Activity}
\label{subsec:rw_heat_retail}

Weather has long been known to affect how much consumers spend \citep{murray2010weather, agarwal2020sunshine}, and card transaction records now allow researchers to follow how extreme heat changes spending in cities from one day to the next. In Melbourne, Sydney, and Adelaide, card spending fell by about 7\% on days that reached 35\,$^{\circ}$C, and most of the decline occurred between noon and 6~p.m. \citep{seijas2026}. Part of this spending returned in the evening and over the following week. Afternoon sales also fell in department and variety stores, even though many of them are located in air-conditioned shopping centers. These results suggest that people change when they shop on hot days, but spending lost on a hot day is only partly made up later. Studies of store sales and household purchases find that weather-related losses are only partly offset later and that extreme heat in particular has a persistent negative effect on household purchases \citep{tran2023sellin, lee2025temperaturedemand}, and in Korean cities spending shows no systematic rebound in the three days after extreme heat \citep{sun2026weather}. In Chinese cities, card consumption also falls on unusually hot days, and the decline is larger in colder regions, where people are less accustomed to heat \citep{lai2022adaptation}.

The same weather can also raise sales in some stores or product categories and lower them in others, depending on where a store is located and what it sells \citep{badorf2020weather, tran2023sellin}, and its effect varies with the season and across regions \citep{tran2023sellin, rose2022}. Because of these differences, a modest change in total spending can hide changes that move in opposite directions. Across 152 Korean cities and counties, card transactions were 3.4\% higher on days when the maximum apparent temperature reached 33\,$^{\circ}$C or more, whereas expenditure was 2.3\% lower \citep{sun2026weather}. On these days people spent more at supermarkets, restaurants, and food retailers and less on home and internet shopping. Studies of Seoul likewise find responses other than a simple decline. Yoo et al.~\citep{yoo2024thermalcomfort} report that monthly sales rose by about 4\% for each additional day above 35\,$^{\circ}$C and attribute this increase to consumers seeking cool, air-conditioned stores. Yu et al.~\citep{yu2026consumer} show that heatwaves move spending between online and offline channels. In some product categories online purchases made up for part of the decline in store spending, but in others they did not.

Most of these studies, however, measure responses for stores, retail chains, or whole cities \citep{badorf2020weather, rose2022, tran2023sellin, seijas2026, lai2022adaptation, sun2026weather}, and those that compare places compare regions or cities rather than neighborhoods. Sun et al.~\citep{sun2026weather} estimate a separate response for each Korean city and relate the differences to climate, coastal location, age structure, and population density, but because their data are recorded by city, they cannot show in which neighborhoods purchases took place. The two studies of spending in Seoul use smaller spatial units, but they ask different questions. Yoo et al.~\citep{yoo2024thermalcomfort} analyze 425 neighborhoods to estimate a single average effect for the city, and they use neighborhood fixed effects to remove lasting differences between neighborhoods from that estimate. Yu et al.~\citep{yu2026consumer} analyze 523 commercial clusters to examine how spending moves between product categories and payment channels, and they find that the characteristics of a cluster relate more to its usual level of spending than to how strongly that spending responds to heatwaves. Existing studies therefore show that heat affects stores, product categories, channels, and cities differently, but not how its effect varies from one neighborhood to another within a city. This study measures how retail spending responds to extreme heat in each of Seoul's 422 neighborhoods and treats the differences between them as the main object of analysis.

\subsection{Population Dynamics, Demand Structure, and Retail Environments}
\label{subsec:rw_population}
\label{subsec:heat_mobility}
\label{subsec:retail_geography}

On hot days people shift time from outdoor to indoor activities \citep{graffzivin2014, chen2012}, and studies using mobile-device and time-use data find that they travel less and spend more time at home or in air-conditioned places such as shopping centers \citep{renninger2025heat, batur2024heat, derakhshan2023}. The reduction is larger for trips that involve more time outdoors. In Spain, short trips that are less likely to be made by car fell the most \citep{renninger2025heat}, and in the United States bus ridership falls more than rail ridership \citep{ngo2024}. The reduction also differs across neighborhoods and income groups \citep{StechemesserWenz2023, renninger2025heat, zhao2026}. Studies that obtain a separate response for each small area show how large these differences can be. In New York City, subway use fell less on hot days in lower-income zip code areas \citep{StechemesserWenz2023}, and in Houston, daytime mobility fell less in census block groups with larger shares of minority and low-income residents \citep{tian2024community}. In Seoul, walking volumes recorded by street sensors rise with temperature up to about 30\,$^{\circ}$C and fall sharply beyond it, with the strongest sensitivity to heat on mixed-use streets \citep{kim2023walking}, and the floating population of commercial clusters fell during the 2018 heatwave, although clusters with more economically complex mixes of businesses appeared to retain more visitors \citep{choi2025population}.

If retail spending follows the people who are present \citep{PerdikakiKesavanSwaminathan2012, TrasbergSoundararajCheshire2021, NavonDeSilva2023}, changes in population should help explain changes in spending. Studies of heat in Seoul have so far used population data either as a control in models of spending \citep{yu2026consumer} or as an outcome without spending \citep{choi2025population}, so how the two responses relate across neighborhoods remains unclear. How strongly spending responds to a change in population may also depend on where a neighborhood's customers come from. Retail geographers have long distinguished shops by how far their customers travel. Large shopping destinations draw many customers from other neighborhoods, whereas everyday shops mainly serve residents who live nearby \citep{christaller1933, berry1958, jonessimmons, dps2016}. Retail areas that depend on visitor and commuter flows are more exposed to shocks that reduce non-resident travel, while everyday retail in residential areas has shown relative continuity through such disruptions \citep{wrigley2011, dolega2015, hill2022, enoch2022}. In Seoul, after COVID-19 cases were disclosed, both mobility and card spending fell less in neighborhoods with higher residential density and more in neighborhoods with greater land-use diversity and retail agglomeration \citep{lee2022public}. The balance between daytime and nighttime population is a long-standing indicator of an area's functional character, distinguishing employment and commercial areas from residential ones \citep{guest1976, liu2012urban}. Read together, these strands suggest a distinction between \textit{imported demand}, sustained by non-resident consumers whose trips can be postponed or redirected when it is hot, and \textit{embedded demand}, sustained by nearby residents meeting routine needs. Because consumer origins are rarely observed, this distinction has to be inferred from population dynamics and land use. This study observes both the change in daytime population and the spending response in every neighborhood of Seoul and relates them to each neighborhood's population structure and retail composition.

Table~\ref{tab:literature} positions this study relative to the studies of heat discussed above. Studies of spending, including those in Seoul, report responses for stores, for cities, or for a city as a whole rather than for each neighborhood. Yoo et al.\ use neighborhood data but report an average effect, and Yu et al.\ include population only as a control. Studies of population come closer in design. Stechemesser and Wenz and Tian et al.\ obtain a separate response for each small area and relate the differences to local characteristics, but they do not observe spending, and Choi et al.\ examine the floating population of commercial clusters without spending. This study measures both responses and obtains a separate spending response for each neighborhood.

\begin{table}[pos=htbp]
\centering
\caption{Summary of related studies on heat, spending, and population. Spending and Population indicate whether the response of spending or of population to heat is analyzed. By small area indicates whether a separate response is obtained for each small area within a city, such as a neighborhood, zip code area, or census block group.}
\label{tab:literature}
\footnotesize
\setlength{\tabcolsep}{8pt}
\renewcommand{\arraystretch}{1.25}
\begin{tabular}{@{}l l l c c c@{}}
\toprule
 & & & \multicolumn{3}{c}{Heat response} \\
\cmidrule(l){4-6}
Study & Study area & Spatial unit & Spending & Population & By small area \\
\midrule
Roth Tran~\citep{tran2023sellin} & United States & Stores & \checkmark & -- & -- \\
Seijas et al.~\citep{seijas2026} & Australia & Cities & \checkmark & -- & -- \\
Sun et al.~\citep{sun2026weather} & South Korea & Cities & \checkmark & -- & -- \\
\addlinespace
Yoo et al.~\citep{yoo2024thermalcomfort} & Seoul & Neighborhoods & \checkmark & -- & -- \\
Yu et al.~\citep{yu2026consumer} & Seoul & Commercial clusters & \checkmark & -- & -- \\
\addlinespace
Choi et al.~\citep{choi2025population} & Seoul & Commercial clusters & -- & \checkmark & -- \\
Stechemesser and Wenz~\citep{StechemesserWenz2023} & New York City & Zip code areas & -- & \checkmark & \checkmark \\
Tian et al.~\citep{tian2024community} & Houston & Census block groups & -- & \checkmark & \checkmark \\
\midrule
This study & Seoul & Neighborhoods & \checkmark & \checkmark & \checkmark \\
\bottomrule
\end{tabular}
\end{table}

\subsection{Neighborhood Economic Heat Sensitivity and Adaptation}
\label{subsec:rw_heat_assessment}

A neighborhood measure of retail heat sensitivity also matters for how cities assess the impacts of heat. Neighborhood-scale heat assessments are used to map where heat risk is concentrated within cities, typically by combining air or surface temperature with census data on the age, income, and housing of residents \citep{Harlan2006, reid2009mapping, Uejio2011, Chakraborty2019, Hsu2021, BenzBurney2021}. Their main outcomes are heat-related deaths and illness \citep{Rosenthal2014, hondula2015geographic}, and heat risk assessments in Seoul follow the same approach \citep{janicke2019seoul, yoo2023diurnal, choi2026heatrisk}. Studies of the economic effects of heat, in contrast, have mostly worked at the scale of whole countries or sectors \citep{santamouris, auffhammer2017, kjellstrom, zhao2021labor}. Existing neighborhood-scale assessments therefore show where residents face the greatest health risk, but few tools map or monitor how local economic activity responds to heat.

If a spending measure is to be read alongside these assessments, what it represents needs to be clear. In the framework of the Intergovernmental Panel on Climate Change, vulnerability includes sensitivity, defined as the degree to which a system is affected, adversely or beneficially, by climate variability or change, as well as the capacity to cope and adapt \citep{ipcc}. Studies of retail areas treat resilience as a dynamic process through which retail centers withstand shocks and adapt or reorganize over longer periods \citep{wrigley2011, dolega2015}, and studies of heat in Seoul have applied the same concept to responses observed within a heat season, such as the retention of visitors in commercial clusters or the reorganization of spending across channels \citep{choi2025population, yu2026consumer}. In this study, retail heat sensitivity refers only to the short-term difference in observed spending between extreme heat days and mild days. Because the measure is signed, a neighborhood can be sensitive in either direction, with spending that falls or rises on hot days. The measure does not show whether a loss is recovered later, how local businesses adapt over time, or whether a neighborhood is resilient.

Card transaction records are well suited to measuring sensitivity in this sense because they are generated every day in every neighborhood as a by-product of ordinary spending. They also measure economic activity directly rather than inferring it from the characteristics of residents. A retail measure built from these records can be updated each heat season and mapped alongside temperature and health indicators. This study therefore presents RHSI as a measure of short-term sensitivity that complements existing assessments of heat risk rather than replacing them.

\section{Methods}
\label{sec:methodology}
\subsection{Analytical Framework}
\label{subsec:analytical_framework}

\begin{figure}[pos=htbp]
\centering
\includegraphics[width=1\linewidth]{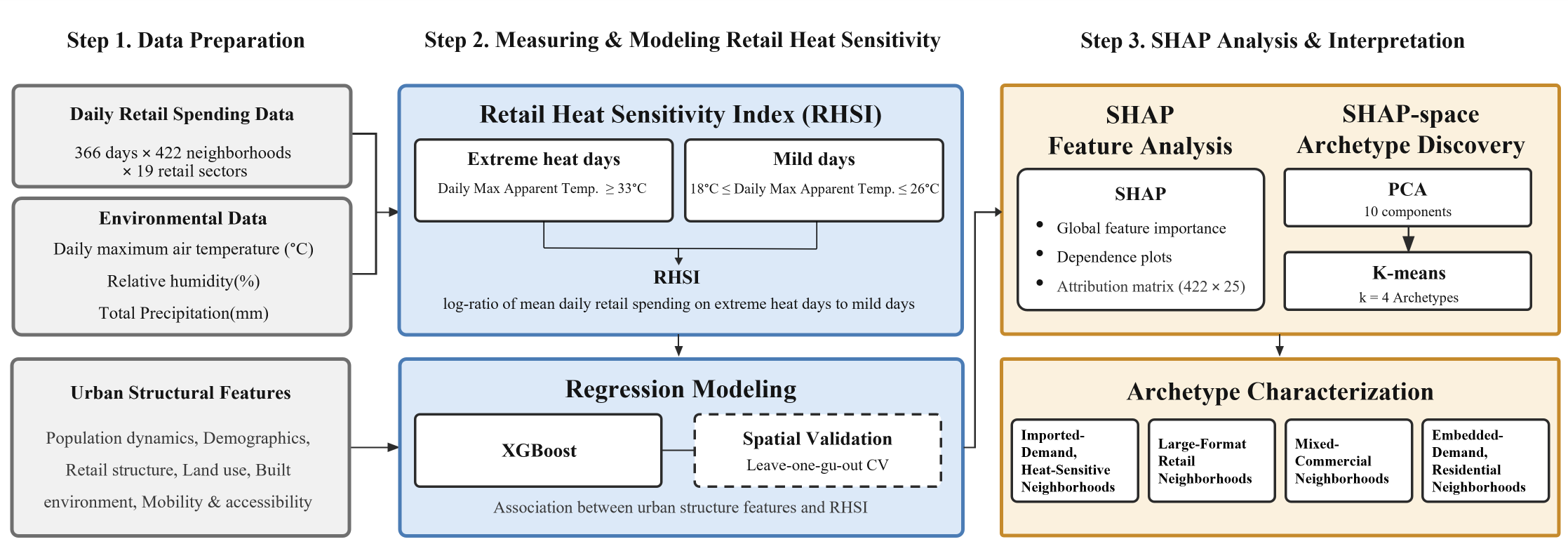}
\caption{Analytical pipeline. Daily retail transaction and environmental data are combined to construct the Retail Heat Sensitivity Index (RHSI). Neighborhood features are related to RHSI through XGBoost regression with leave-one-district-out cross-validation, and SHAP interpretation produces a $422 \times 25$ attribution matrix. PCA and KMeans partition this matrix into four archetypes, which are characterized by their population dynamics and land-use and retail profiles as (A) Imported-Demand, Heat-Sensitive Neighborhoods, (B) Large-Format Retail Neighborhoods, (C) Mixed-Commercial Neighborhoods, and (D) Embedded-Demand, Residential Neighborhoods.}
\label{fig:pipeline}
\end{figure}

Figure~\ref{fig:pipeline} summarizes the analytical pipeline, from the raw data sources through RHSI construction, modeling and interpretation, and SHAP-space archetype discovery, to the characterization of the resulting archetypes.

\subsection{Study Area}
\label{subsec:study_area}

The study area is Seoul, South Korea. Seoul experiences extreme heat every summer, when daily maximum apparent temperatures frequently exceed $33^{\circ}$C \citep{KMAHeatAdvisory2023}. Within the city, thermal stress is more severe in densely built areas \citep{ngarambe2020synergies}, and heat risk is concentrated where thermal hazard, population exposure, and social vulnerability overlap \citep{choi2026heatrisk}. Seoul therefore allows retail responses to the same extreme heat days to be compared across neighborhoods with very different urban characteristics.

\begin{figure}[pos=htbp]
\centering
\includegraphics[width=\linewidth]{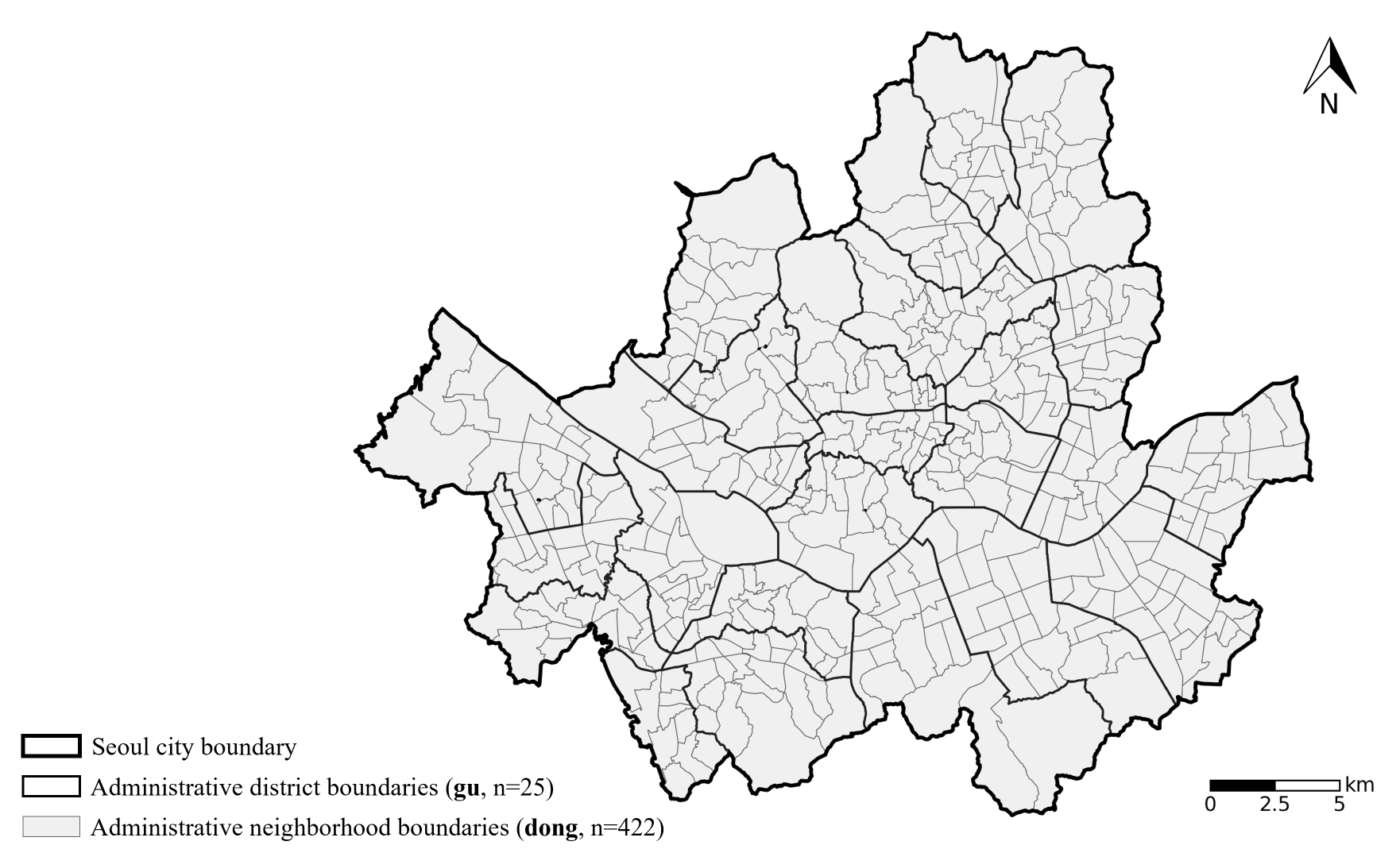}
\caption{Study area. The analysis covers 422 neighborhoods in the 25 districts of Seoul. Map lines delineate study areas and do not necessarily depict accepted national boundaries.}
\label{fig:study_area}
\end{figure}

Seoul consists of 25 districts, and each district is divided into neighborhoods. We use the neighborhood as the unit of analysis because it is the finest spatial unit at which the transaction data are released. The analysis covers 422 neighborhoods across all 25 districts (Figure~\ref{fig:study_area}, Section~\ref{subsec:retail_transaction_data}).

\subsection{Data}
\label{subsec:data}

\subsubsection{Retail Transaction Spending Data}
\label{subsec:retail_transaction_data}

The primary data source is a proprietary daily credit-card transaction dataset recording retail spending across Seoul during the 2024 calendar year, provided by the Seoul AI Foundation. The dataset records card payments only and does not include cash or other payment methods, so RHSI describes spending made by card rather than all retail spending. The dataset contains daily transaction counts and their total spending amounts on the neighborhood level, separately for the full economy and for the retail sector. Retail spending is the sum of 19 merchant categories, which we group into four types: dining and beverage (Korean, Japanese, Western, and Chinese restaurants, bakeries, coffee shops, fast food, and liquor stores), everyday retail (chain and independent supermarkets and convenience stores), general retail (department stores, shopping malls, clothing, fashion accessories, watches and jewelry, and household and imported goods), and large-format retail (hypermarkets and discount stores). The shares of these four types describe the retail composition of each neighborhood. The analysis covers 422 neighborhoods across all 25 districts, after excluding three neighborhoods (Hang-dong, Dunchon 1-dong, and Banpobon-dong) that were undergoing redevelopment and recorded few or no transactions during the study period.

\subsubsection{Environmental Data}
\label{subsec:environmental_data}

Hourly air temperature, relative humidity, and precipitation for each neighborhood were obtained from the Korea Meteorological Administration (KMA), which provides neighborhood-level values based on its automated weather station (AWS) network. Apparent temperature was computed for each hour from air temperature and relative humidity using the KMA apparent-temperature formula \citep{KMAApparentTemp}, with wet-bulb temperature estimated using Stull's approximation \citep{stull2011}. The highest of these hourly values on each day gave the daily maximum apparent temperature of each neighborhood, which was used to classify the day. A day was treated as rainy if any precipitation was recorded in the neighborhood. Extreme heat days were identified using a threshold of daily maximum apparent temperature $\geq 33^{\circ}\mathrm{C}$, the temperature criterion of the KMA heat wave advisory, which since 2023 has been based on apparent rather than air temperature \citep{KMAHeatAdvisory2023}. Mild days were defined as non-rainy, neighborhood-specific days with daily maximum apparent temperature between $18^{\circ}\mathrm{C}$ and $26^{\circ}\mathrm{C}$, a range chosen with reference to the no-thermal-stress category of the Universal Thermal Climate Index \citep{utci2013}. Public holidays were excluded from both heat- and mild-day sets so that holiday spending does not affect either set. Table~S1 in the Supplementary Material summarizes the number, date range, and weekend share of extreme heat days and mild days across neighborhoods.

\subsubsection{Urban Structural Data}
\label{subsec:urban_structural_data}

Neighborhood features were compiled from administrative and geospatial sources. These sources include the Seoul Open Data Portal, the Environmental Geographic Information Service (EGIS), the Ministry of Land, Infrastructure and Transport (MOLIT), Seoul Metro, and the transaction dataset itself. Detailed variable definitions and sources are provided in Table~\ref{tab:variable_dictionary}.

\subsection{Retail Heat Sensitivity Index Construction}
\label{subsec:hsi_construction}

The Retail Heat Sensitivity Index (RHSI) is the study's primary outcome variable. It is based on average daily retail spending, measured as the total amount spent in Korean won.

Retail spending varies substantially across neighborhoods due to differences in population size, commercial concentration, and overall economic scale that are unrelated to heat. Using raw spending would confound heat sensitivity with baseline retail activity, since a large commercial hub with ten times the retail spending of a residential neighborhood would generate larger absolute losses from the same proportional heat effect without being more heat-sensitive in any structural sense. RHSI is therefore defined as a log-ratio measure of the difference in average daily retail spending between extreme heat days and mild days, relative to each neighborhood's own baseline. Heat and mild days are identified using the apparent-temperature thresholds of Section~\ref{subsec:environmental_data}. This comparison is what makes daily resolution essential, as monthly or quarterly aggregation would pool extreme heat days and other days and obscure the heat-specific component of retail activity change.

Formally, for each neighborhood $i$, RHSI is defined as
\begin{equation}
\text{RHSI}_i = \ln\left(\frac{\overline{T}_{\text{hot},i}}{\overline{T}_{\text{mild},i}}\right)
\label{eq:hsi}
\end{equation}
where $\overline{T}_{\text{hot},i}$ is the average daily retail spending in neighborhood $i$ across all extreme heat days (daily maximum apparent temperature $\geq 33^{\circ}\mathrm{C}$) and $\overline{T}_{\text{mild},i}$ is the corresponding average across all mild days ($18^{\circ}\mathrm{C} \leq$ daily maximum apparent temperature $\leq 26^{\circ}\mathrm{C}$). For example, if average daily retail spending is KRW 500,000 on extreme heat days and KRW 550,000 on mild days, the RHSI is \(\ln(500{,}000/550{,}000)=-0.095\), corresponding to a 9.1\% reduction in spending on extreme heat days. Beyond its relative construction, the log-ratio has two further properties suited to this application. It is symmetric around zero, with positive values indicating higher spending on extreme heat days, negative values lower spending, and zero equal average spending on the two sets of days. It also yields a well-behaved continuous target for regression, as the log transformation compresses large ratios across neighborhoods.

RHSI is computed on retail spending only, excluding financial services, utility payments, and other non-retail categories. The retail share of each neighborhood's total card spending enters the model separately, accounting for variation in retail intensity across neighborhoods.

\subsection{Feature Engineering}
\label{subsec:feature_engineering}

Twenty-five neighborhood features were compiled across six conceptual groups: two population-dynamics measures, two demographic measures, nine retail-structure measures, six land-use shares, three built-environment measures, and three mobility and accessibility measures. Twenty-four of these features describe characteristics of the neighborhood itself, such as its population composition, retail mix, land use, built environment, and accessibility. The remaining feature, $\Delta$DayPop, instead describes how the neighborhood's daytime population changes on extreme heat days. Three variables present in the raw dataset were excluded prior to modeling. These are total spending ($T_{\text{all}}$), retail spending ($T_{\text{retail}}$), and a heat-sensitivity index computed on all card spending rather than on retail alone ($\text{hsi}_{\text{all}}$). These are either direct inputs to RHSI construction, whose reuse as predictors would induce target leakage, or broad activity measures not aligned with the study's objective of explaining retail heat sensitivity from neighborhood features.

\textbf{Population dynamics} are the two features most directly connected to the mobility mechanism. The daytime-to-nighttime population ratio (DNPR = Daytime Population / Nighttime Population) indicates the relative concentration of daytime population compared with nighttime population within a neighborhood and serves as an indirect indicator of potential non-resident activity. Both populations are taken from the Seoul Living Population data for 2024, with daytime defined as 06:00 to 22:00 and nighttime as the remaining hours. A value above one indicates a daytime population larger than the nighttime population, as is typical of commercial and employment areas, while a value below one indicates a primarily residential character \citep{guest1976}. $\Delta$DayPop measures the proportional change in ambient daytime population between extreme heat days and mild days, defined as the log-ratio of average daytime population on extreme heat days to average daytime population on mild days:

\begin{equation}
\Delta\text{DayPop}_i = \ln\left(\frac{\overline{\text{DayPop}}_{\text{hot},i}}{\overline{\text{DayPop}}_{\text{mild},i}}\right)
\label{eq:deltadaypop}
\end{equation}

Negative values indicate that heat is associated with a reduction in ambient daytime population, and positive values indicate an increase. $\Delta$DayPop is derived from the Seoul Living Population dataset, a neighborhood-level ambient-population estimate based on mobile-signaling data. Unlike the other features, $\Delta$DayPop is measured on the same days as RHSI. It therefore describes a response that occurs alongside the spending response rather than a characteristic of the neighborhood, and its association with RHSI indicates that population and spending change together on hot days rather than that one causes the other.

\textbf{Demographics} features describe the resident population composition of each neighborhood. Elderly share is the proportion of residents aged 65 and above, and low-income share the proportion of residents who are economically vulnerable.

\textbf{Retail structure} features describe the composition of retail activity in each neighborhood. For each of the four merchant categories (dining-and-beverage, everyday retail, general retail, and large-format retail), two measures are constructed: the category's share of total card spending in the neighborhood and its share of retail-only spending. This dual specification lets the model separate the composition of retail spending from the retail intensity of the neighborhood's overall transaction profile. Together with the retail-share feature introduced in Section~\ref{subsec:hsi_construction}, these constitute the nine retail-structure measures. Everyday retail share represents the prevalence of neighborhood-serving daily-needs retail, such as convenience stores, pharmacies, bakeries, and household goods stores.

\textbf{Land use composition} features give the share of neighborhood land area in each functional category: residential, commercial, leisure, transportation, public facility, and green space.

\textbf{Built environment} features are activity facility density, aged housing share, and land price per square meter. Land price serves as a proxy for commercial centrality and development intensity, and aged housing share for neighborhood vintage and physical character.

\textbf{Mobility and accessibility} features are subway access coverage, bus stop density, and parking capacity, capturing the ease of reaching and moving within each neighborhood by different transport modes. 

\begingroup
\captionsetup[longtable]{font=normalsize, labelfont=bf, justification=raggedright, singlelinecheck=false}
\renewcommand{\baselinestretch}{1}\selectfont
\footnotesize
\setlength{\LTpre}{\baselineskip}
\setlength{\LTpost}{\medskipamount}
\setlength{\tabcolsep}{5pt}
\renewcommand{\arraystretch}{1.25}
\begin{longtable}{@{}>{\raggedright\arraybackslash}p{0.15\linewidth} >{\raggedright\arraybackslash}p{0.28\linewidth} >{\raggedright\arraybackslash}p{0.34\linewidth} >{\raggedright\arraybackslash}p{0.13\linewidth}@{}}
\caption{Variable dictionary for the 25 independent features.}
\label{tab:variable_dictionary} \\
\toprule
\textbf{Feature group} & \textbf{Feature} & \textbf{Definition} & \textbf{Source} \\
\midrule
\endfirsthead
\toprule
\textbf{Feature group} & \textbf{Feature} & \textbf{Definition} & \textbf{Source} \\
\midrule
\endhead
\midrule
\multicolumn{4}{r}{\footnotesize\textit{Continued on next page}} \\
\endfoot
\bottomrule
\endlastfoot

\textbf{Population dynamics} & DNPR & Mean hourly population from 06:00 to 22:00 divided by that in the remaining hours, 2024. & Seoul Open Data Portal \\
 & $\Delta$DayPop & Log-ratio of mean daytime population, extreme heat days over mild days. & Seoul Open Data Portal \\
\addlinespace
\textbf{Demographics} & Elderly share & Elderly population as a share of neighborhood population. & Seoul Open Data Portal \\
 & Low-income share & Low-income population as a share of neighborhood population. & Seoul Open Data Portal \\
\addlinespace
\textbf{Retail structure} & Retail share & Retail spending as a share of total card spending. & Seoul AI Foundation \\
 & Dining-and-beverage share (all) & Dining-and-beverage as a share of total card spending. & Seoul AI Foundation \\
 & Everyday retail share (all) & Everyday retail as a share of total card spending. & Seoul AI Foundation \\
 & General retail share (all) & General retail as a share of total card spending. & Seoul AI Foundation \\
 & Large-format retail share (all) & Large-format retail as a share of total card spending. & Seoul AI Foundation \\
 & Dining-and-beverage share (retail) & Dining-and-beverage as a share of retail spending. & Seoul AI Foundation \\
 & Everyday retail share (retail) & Everyday retail as a share of retail spending. & Seoul AI Foundation \\
 & General retail share (retail) & General retail as a share of retail spending. & Seoul AI Foundation \\
 & Large-format retail share (retail) & Large-format retail as a share of retail spending. & Seoul AI Foundation \\
\addlinespace
\textbf{Land use composition} & Residential area share & Residential land as a share of neighborhood area. & EGIS \\
 & Commercial area share & Commercial land as a share of neighborhood area. & EGIS \\
 & Leisure area share & Leisure and recreation land as a share of neighborhood area. & EGIS \\
 & Transportation area share & Transportation land as a share of neighborhood area. & EGIS \\
 & Public facility area share & Public and institutional land as a share of neighborhood area. & EGIS \\
 & Green space share & Vegetation and open space as a share of neighborhood area. & EGIS \\
\addlinespace
\textbf{Built environment} & Activity facility density & Facilities that draw visitors, such as schools, public offices, department stores, and cinemas, per km\textsuperscript{2}. & Seoul Open Data Portal \\
 & Aged housing share & Units 20 or more years old as a share of housing stock. & MOLIT \\
 & Land price & Log mean official land price per m\textsuperscript{2}. & MOLIT \\
 \addlinespace
\textbf{Mobility \& accessibility} & Subway access coverage & Share of neighborhood area within 1 km of a subway station. & Seoul Metro \\
 & Bus stop density & Bus stops per km\textsuperscript{2}. & Seoul Open Data Portal \\
 & Parking capacity & Parking spaces per km\textsuperscript{2}. & Seoul Open Data Portal \\
\bottomrule
\end{longtable}
\vspace{2pt}
\noindent{\footnotesize\renewcommand{\baselinestretch}{1}\selectfont\textit{Note:} EGIS = Environmental Geographic Information Service; MOLIT = Ministry of Land, Infrastructure and Transport.}
\endgroup

\subsection{Retail Heat Sensitivity Modeling}
\label{subsec:modelling}

The modeling stage is explanatory rather than predictive. It examines which neighborhood features are associated with variation in RHSI across Seoul's neighborhoods and how these associations vary across the observed range of each feature. As a model-free check of these associations, we also report Spearman rank correlations between RHSI and the two population-dynamics features across all 422 neighborhoods.

\textbf{Ridge regression baseline.} A Ridge regression model was estimated as a linear benchmark, quantifying how much variation in RHSI is explained under an additive, linear specification.

\textbf{XGBoost regression.} The main model uses gradient-boosted trees (XGBoost) \citep{chen2016}, which relax the linearity and additivity constraints of the Ridge benchmark. The association between daytime population change and RHSI may show threshold behavior rather than a constant marginal effect, and the sensitivity associated with one feature may depend on the level of another \citep{lee2025vitality, kang2026electricity, choi2026birth}. Urban studies have used the same approach to relate urban form and land use to housing rents, mixed land use, and urban heat \citep{peng2025tod, liang2026mixed, zhang2026lcz}. Final hyperparameters are reported in the reproducibility note at the end of Section~\ref{subsec:archetype_discovery}.

\textbf{Spatial validation: Leave-One-Group-Out Cross-Validation by District (LOGO-CV).} Standard k-fold cross-validation randomly partitions observations into training and test sets, which means training
and test neighborhoods can be geographically adjacent and share local spatial structure. For spatially autocorrelated outcomes this inflates performance estimates \citep{roberts2017}. LOGO-CV instead holds out all neighborhoods within one district at a time, trains on the remaining 24 districts, and predicts on the held-out district. Performance therefore reflects generalization to unseen districts rather than local interpolation. Model performance was evaluated using $R^2$, MAE, and RMSE across all 25 district folds; results are reported in Section~\ref{subsec:hsi_and_performance} and Table~\ref{tab:model_performance}. Because each fold predicts an entire unseen district, and because RHSI, as a ratio of daily averages, also contains day-to-day variation unrelated to urban structure, out-of-sample $R^2$ values should be read against this demanding setting rather than compared with in-sample fits.

\subsection{Model Interpretation Through SHAP}
\label{subsec:shap_discovery}

Predictive performance establishes that neighborhood features are associated with RHSI, but not which features matter, by how much, or how their contributions vary across feature values. SHAP \citep{lundberg2017} addresses this by decomposing each neighborhood's predicted RHSI into additive feature contributions. Because these contributions are computed for each neighborhood, they can also show that the same feature pushes predictions in different directions in different places \citep{lundberg2020local, hong2025uhi, zhang2026lcz}.

\textbf{Global feature importance.} Aggregating SHAP absolute values across all 422 neighborhoods yields a global importance ranking that identifies which features are most consistently associated with RHSI variation
citywide.

\textbf{SHAP dependence and positive ranges.} For the twelve highest-ranked features, SHAP dependence plots show how each feature's contribution to predicted RHSI varies across its observed range. To summarize the shape of each relationship, a generalized additive model (GAM) is fitted to the SHAP values against the corresponding feature values. The feature-value intervals over which the fitted curve lies above zero are reported as positive ranges, together with the value at which the curve peaks and the direction of change across the range. These ranges are model-based reference intervals rather than validated thresholds. Each GAM was fitted separately for each feature using pyGAM \citep{serven2018pygam}, with a cubic spline basis of eight basis functions and the default smoothing parameter ($\lambda = 0.6$), and was evaluated on a grid of 300 equally spaced points across the observed range of the feature.

\textbf{The SHAP attribution matrix.} For each of the 422 neighborhoods, SHAP analysis produces a 25-dimensional vector recording how the model distributes that neighborhood's predicted RHSI across features. Stacked, these vectors form a $422 \times 25$ attribution matrix that serves as the input to the archetype discovery stage.

\subsection{SHAP-Space Archetype Discovery Using PCA and KMeans}
\label{subsec:archetype_discovery}

\textbf{Why cluster SHAP values rather than outcomes or raw features.} RHSI alone measures how strongly each neighborhood responds to heat but not the factors behind that response, whereas raw urban features describe structural characteristics whether or not they relate to RHSI. SHAP attribution vectors combine both, because each vector records how every feature contributes to a neighborhood's predicted RHSI. Neighborhoods grouped on these vectors therefore share a similar heat response and the features associated with it.

\textbf{Archetype discovery workflow.} We standardized the SHAP attribution matrix and reduced it to its first 10 principal components \citep{jolliffe2016pca}, which explain 67.8\% of the variance. This step reduces noise and collinearity before clustering. We then clustered the reduced matrix using KMeans \citep{macqueen1967kmeans} and selected the number of clusters with the elbow criterion \citep{thorndike1953elbow} on the within-cluster sum of squares (WCSS). As shown in Figure~S1, the decrease in WCSS is large for the second and third clusters and becomes much smaller from the fourth cluster onward. We set $k = 4$, which lies at this transition and yields groups that remain interpretable.

\textbf{Archetype profiling and interpretation.} We characterized each archetype by its distribution of RHSI values, its mean SHAP contribution for each feature, and the mean values of the original urban structural variables. The mean SHAP contributions identify the features that most distinguish an archetype from the citywide pattern. We quantified pairwise differences between archetypes on each feature with Cohen's $d$ (Table~S3). We selected the three neighborhoods nearest each archetype centroid in standardized SHAP space as representative neighborhoods. TreeSHAP force plots decompose their predictions, and satellite and street-level imagery provides spatial context. The archetype labels summarize each group's population dynamics, land use, and retail structure. Because consumers' origins are not observed, these labels describe inferred demand profiles rather than measured customer composition.

\textbf{Reproducibility.} We ran all stochastic procedures with \texttt{random\_state = 42}, including the XGBoost model and the KMeans step, which used ten initializations. PCA used deterministic settings. The final XGBoost model used 300 estimators, a maximum depth of 3, a learning rate of 0.03, a subsample ratio of 0.8, a column subsample ratio of 0.8, an L2 regularization parameter of 1.0, and the \texttt{reg:squarederror} objective. All analyses used xgboost 3.2.0, shap 0.52.0, and scikit-learn 1.8.0.

\section{Results}
\label{sec:results}
\subsection{Retail Heat Sensitivity and Model Performance}
\label{subsec:hsi_and_performance}

\begin{figure}[pos=H]
\centering
\includegraphics[width=\linewidth]{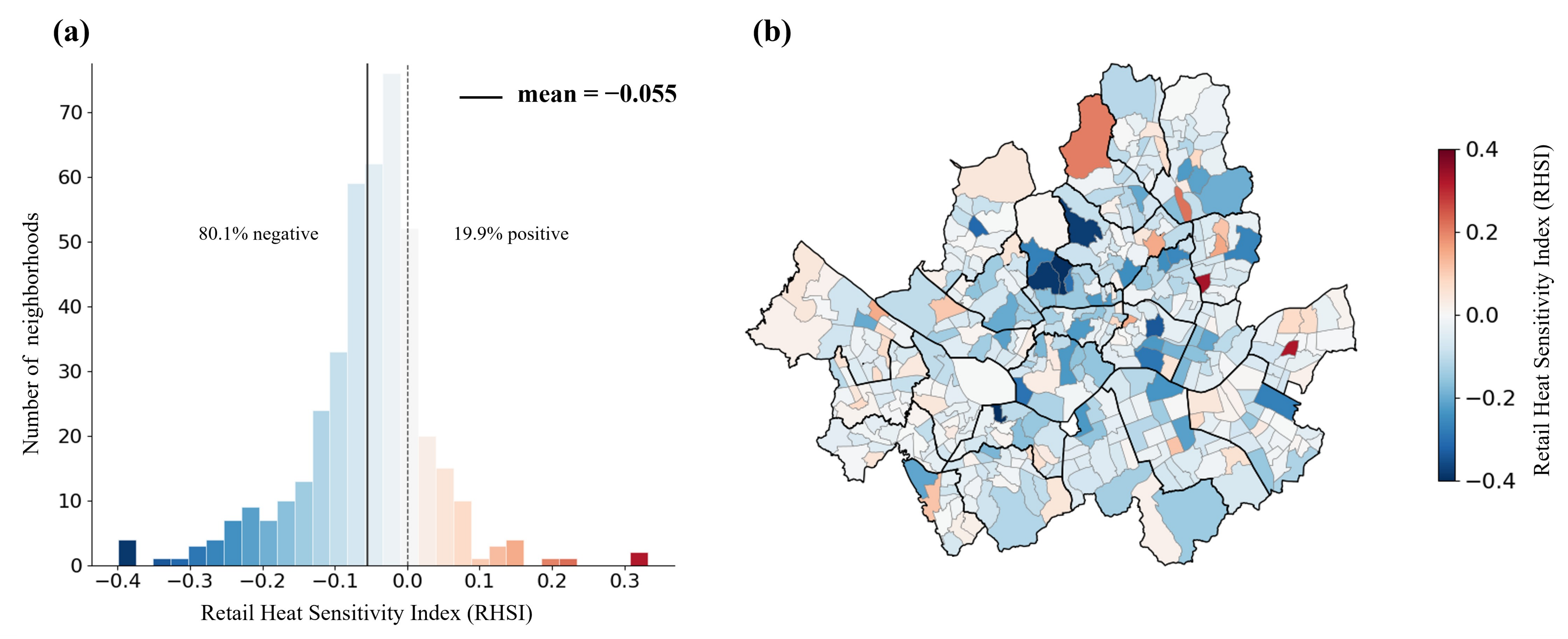}
\caption{Distribution of the Retail Heat Sensitivity Index (RHSI) across Seoul's neighborhoods (n = 422).
RHSI is the dimensionless natural logarithm of the ratio of mean daily total retail spending in
Korean won on extreme heat days to that on mild days. (a) Histogram of RHSI across all 422
neighborhoods; the solid line marks the citywide mean ($-0.055$) and the dashed line marks RHSI $= 0$, and the
y-axis reports the number of neighborhoods. (b) Spatial distribution of RHSI, with neighborhoods shaded by value and
district boundaries drawn in black. In both panels, color encodes RHSI on a common diverging scale
centered at zero, from blue (lower spending on extreme heat days) to red (higher spending on extreme heat days).}
\label{fig:hsi_distribution}
\end{figure}

Across the 422 neighborhoods, the mean RHSI is $-0.055$ (SD $= 0.090$, range $-0.400$ to $+0.332$). We refer to this unweighted average over neighborhoods as the citywide mean. It describes a typical neighborhood rather than the change in Seoul's total retail sales. The distribution is left-skewed. Of the 422 neighborhoods, 338 (80.1\%) record negative RHSI, indicating lower retail spending on extreme heat days, while 84 (19.9\%) record positive values (Figure~\ref{fig:hsi_distribution}a). Negative RHSI is widespread across the city, and the spatial distribution of values is shown in Figure~\ref{fig:hsi_distribution}b.

The XGBoost model trained on the 25 neighborhood features achieves a leave-one-district-out cross-validated $R^2$ of 0.305, a modest improvement over the Ridge regression benchmark (Table~\ref{tab:model_performance}). 
Because LOGO-CV holds out entire districts, these estimates reflect generalization across distinct spatial contexts rather than local interpolation. 
All subsequent analyses are based on the SHAP decomposition of the XGBoost predictions.

\begin{table}[pos=H]
\centering
\caption{Leave-one-district-out cross-validation performance. Out-of-fold metrics
aggregated across all 25 district folds (422 neighborhoods). Ridge features were standardized within each
training fold; XGBoost was applied to unscaled features. Specific model configuration is explained in Section~\ref{subsec:archetype_discovery}.}
\label{tab:model_performance}
\setlength{\tabcolsep}{8pt}
\begin{tabular}{l @{\hspace{3em}} c c c}
\toprule
Model & $R^2$ & MAE & RMSE \\
\midrule
Ridge (benchmark) & 0.281 & 0.0520 & 0.0758 \\
XGBoost (final) & 0.305 & 0.0522 & 0.0745 \\
\bottomrule
\end{tabular}
\end{table}

\subsection{Global Drivers of Retail Heat Sensitivity}
\label{subsec:global_drivers}

\begin{figure}[pos=H]
\centering
\includegraphics[height=0.35\textheight, keepaspectratio]{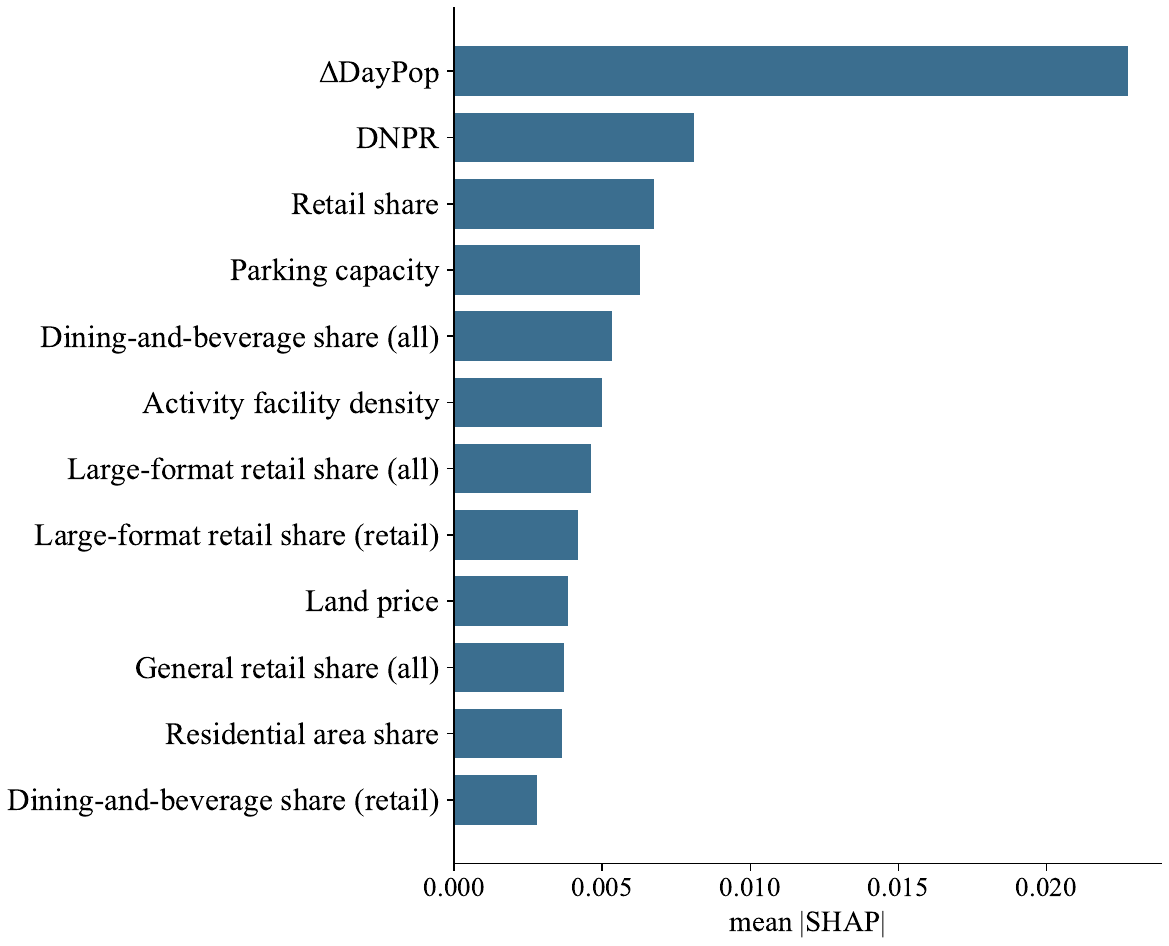}
\caption{Global SHAP importance of the top 12 features across 422 neighborhoods, measured as mean absolute SHAP values on the RHSI log-ratio scale.}
\label{fig:mechanisms}
\end{figure}

SHAP values decompose each prediction into feature-level contributions, allowing us to examine what underlies variation in RHSI across neighborhoods. Figure~\ref{fig:mechanisms} summarizes the global importance ranking, and Table~\ref{tab:shap_importance} reports how the main feature contributions vary across their observed ranges, with the corresponding dependence plots in Figure~S2.

\textbf{$\Delta$DayPop}, the log-ratio of de facto daytime population on extreme heat days to that on mild days, is the most important feature for predicting RHSI (Figure~\ref{fig:mechanisms}). Its mean absolute SHAP value (0.0227) is roughly three times that of DNPR (0.0081; Table~\ref{tab:shap_importance}), indicating that predicted RHSI is closely tied to whether a neighborhood retains or loses its daytime population during extreme heat. The dependence plot further shows that larger declines in daytime population on extreme heat days lower predicted RHSI, whereas neighborhoods with stable or increasing daytime populations receive near-zero or modestly positive contributions (Figure~S2). This suggests that retail spending is lowest relative to mild days where daytime population is also lower on extreme heat days. Because $\Delta$DayPop is measured on the same days as RHSI (Section~\ref{subsec:feature_engineering}), its high importance indicates that population and spending change together on extreme heat days rather than that population change drives the spending response. 

\begin{table}[pos=H]
\centering
\caption{Global SHAP importance of the top 12 features, ranked by mean absolute SHAP value across all 422 neighborhoods. Positive range gives the feature values at which the fitted curve in Figure~S2 is positive, positive peak the value at which it is highest, and shape the direction of the dependence. Ranges are model-based reference intervals rather than validated thresholds.}
\label{tab:shap_importance}
\footnotesize
\setlength{\tabcolsep}{6pt}
\renewcommand{\arraystretch}{1.2}
\resizebox{\textwidth}{!}{%
\begin{tabular}{c l c c c c}
\toprule
Rank & Feature & Mean $|\text{SHAP}|$ & Positive range & Positive peak & Shape \\
\midrule
1  & $\Delta$DayPop & 0.0227 & $(-0.024, 0.081)$ & 0.029 & + then $-$ \\
2  & DNPR & 0.0081 & $(0.559, 0.956)$ & 0.559 & $-$ then + \\
3  & Retail share & 0.0068 & $(0.031, 0.049) \cup (0.609, 0.927)$ & 0.927 & $-$ then + \\
4  & Parking capacity & 0.0063 & $(8{,}196,\ 33{,}025)$ & 17{,}419 & + then $-$ \\
5  & Dining-and-beverage share (all) & 0.0053 & $(0.012, 0.220)$ & 0.012 & $-$ then + \\
6  & Activity facility density & 0.0050 & $(24, 111)$ & 24 & $-$ then + \\
7  & Large-format retail share (all) & 0.0046 & $(0.134, 0.832)$ & 0.832 & + \\
8  & Large-format retail share (retail) & 0.0042 & $(0.078, 0.897)$ & 0.897 & + \\
9  & Land price & 0.0038 & $(14.35, 15.21)$ & 14.77 & + then $-$ \\
10 & General retail share (all) & 0.0037 & $(0.000, 0.023)$ & 0.000 & $-$ then + \\
11 & Residential area share & 0.0037 & $(0.000, 0.019) \cup (0.316, 0.795)$ & 0.795 & $-$ then + \\
12 & Dining-and-beverage share (retail) & 0.0028 & $(0.025, 0.413) \cup (0.778, 0.884)$ & 0.025 & $-$ then + \\
\bottomrule
\end{tabular}%
}
\end{table}

\textbf{DNPR}, the ratio of daytime to nighttime population, is the second most important feature (Figure~\ref{fig:mechanisms}). Its mean absolute SHAP value (0.0081) is well below that of $\Delta$DayPop but above those of all remaining features (Table~\ref{tab:shap_importance}). Values above one indicate a daytime population larger than the nighttime population, which may reflect non-resident activity, whereas values below one indicate a more residential population. DNPR contributions are positive where the daytime population is smaller than the nighttime population and become negative as the ratio approaches one, with the fitted curve crossing zero at 0.956 (Table~\ref{tab:shap_importance}).

Other urban and retail indicators make smaller contributions. Retail share, parking capacity, dining-and-beverage share (all), activity facility density, and large-format retail share (all) appear among the leading predictors; their mean absolute SHAP values are below that of $\Delta$DayPop and DNPR. The feature-value ranges over which each of these indicators contributes positively to predicted RHSI are listed in Table~\ref{tab:shap_importance}.

Overall, changes in daytime population on extreme heat days are moderately associated with RHSI across the 422 neighborhoods (Spearman $\rho = +0.38$), and RHSI is modestly lower where DNPR is higher ($\rho = -0.28$), although these associations do not establish population change as a channel.

\subsection{Archetypes of Retail Heat Response}
\label{subsec:archetypes_results}
\label{subsec:four_archetypes}

The global ranking and dependence plots describe each feature separately, averaged over all neighborhoods. They do not show which features combine to produce a given neighborhood's predicted RHSI, and two neighborhoods with similar predictions can reach them through different combinations. We therefore cluster the SHAP attribution matrix, representing each neighborhood by its 25-dimensional SHAP vector, and obtain four archetypes (Section~\ref{subsec:archetype_discovery}). The four archetypes have distinct mean SHAP profiles, indicating that the model explains each group's predicted RHSI through a different combination of features (Table~S4).

\begin{figure}[pos=H]
\centering
\includegraphics[width=\linewidth]{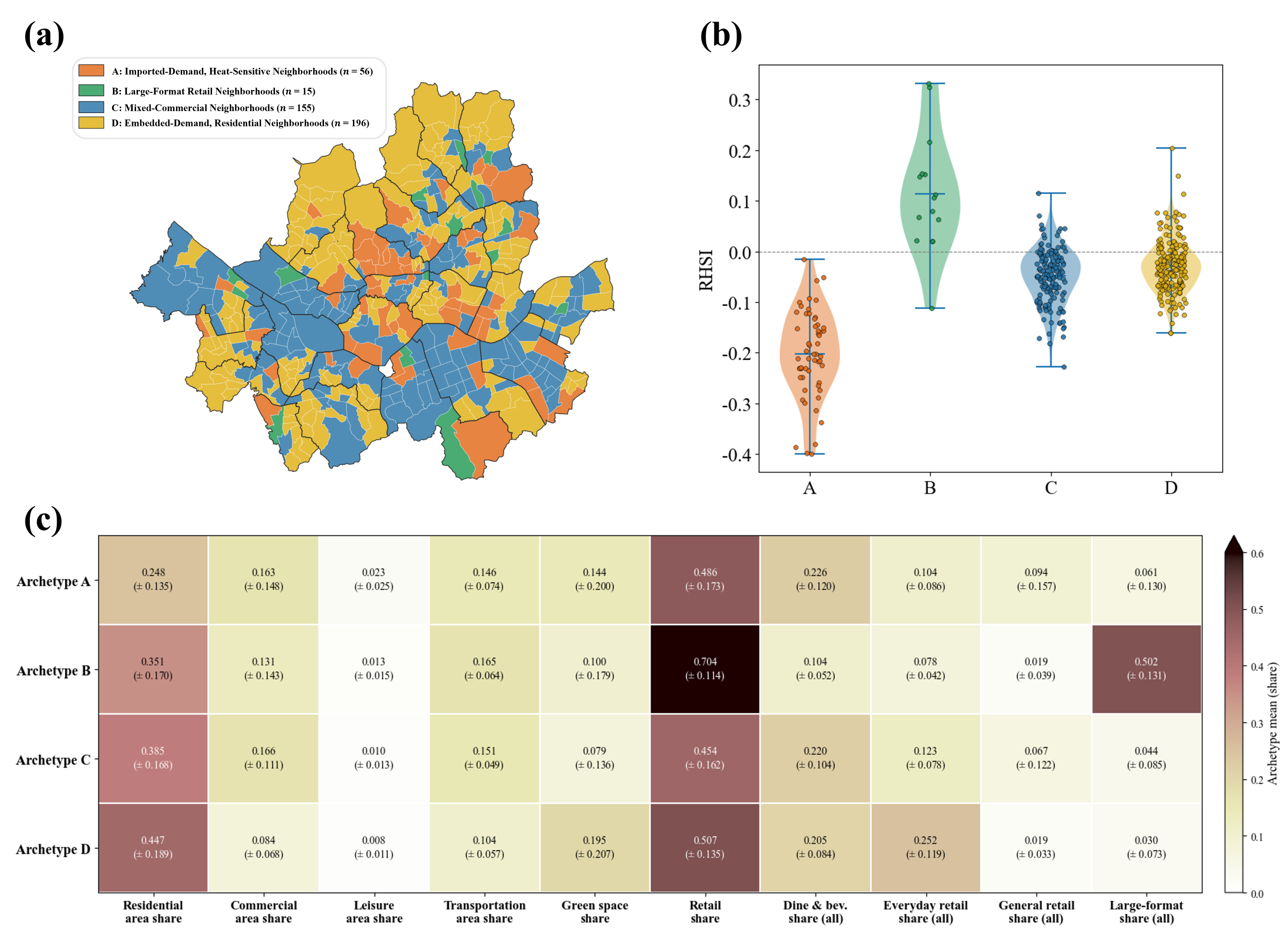}
\caption{Four retail heat-response archetypes identified from the SHAP attribution matrix. (a) Spatial distribution of the archetypes. (b) RHSI by archetype, with each neighborhood shown as a point. (c) Archetype means of the land-use and retail-structure shares used to characterize each archetype in the following subsections, labeled with means $\pm$ within-archetype standard deviations. Values for all 25 features are reported in Table~S2.}
\label{fig:archetypes}
\end{figure}

Beyond these model attributions, the four archetypes also vary in size, heat response, and the demand profiles they appear to serve (Figure~\ref{fig:archetypes}). In terms of size, Archetypes C ($n = 155$) and D ($n = 196$) dominate, together covering 83\% of all neighborhoods (Figure~\ref{fig:archetypes}a). Heat responses differ most sharply between the two smaller archetypes. Archetype A ($n = 56$) shows the most negative mean RHSI ($-0.203$), whereas Archetype B ($n = 15$) is the only one with a positive mean ($+0.114$, Figure~\ref{fig:archetypes}b). The demand profiles are inferred from population dynamics and land use (Figure~\ref{fig:archetypes}c, Table~S2). Archetype A has the highest DNPR and has high shares of leisure, dining, and general retail, suggesting greater reliance on consumers outside the neighborhood (Imported-Demand, Heat-Sensitive Neighborhoods). In contrast, Archetype D has a smaller daytime than nighttime population and has the highest shares of residential land and everyday retail, suggesting that it mainly serves local residents (Embedded-Demand, Residential Neighborhoods). Archetype C combines features of both profiles (Mixed-Commercial Neighborhoods), while Archetype B is distinguished by its large-format retail (Large-Format Retail Neighborhoods). Pairwise differences between archetypes for each feature are reported in Table~S3.

\subsubsection{Archetype A: Imported-Demand, Heat-Sensitive Neighborhoods ($n = 56$; mean RHSI $= -0.203$)}

Archetype A has the most negative retail heat response of the four archetypes. All 56 neighborhoods record a negative RHSI (Figure~\ref{fig:archetypes}b), and the group mean ($-0.203$) is the lowest of any archetype, well below the citywide mean (Table~S2). These neighborhoods have the highest DNPR (1.559), meaning that their daytime population is on average about 1.56 times their nighttime population. They also have the most negative $\Delta$DayPop ($-0.056$), which corresponds to a decline in daytime population of about 5\% on extreme heat days and is the largest decline of any archetype. Archetype A thus has the largest daytime population relative to its residents but also loses the largest share of that daytime population on extreme heat days.

Archetype A also has the highest shares of leisure area (0.023), general retail (0.094), and dining and beverage (0.226) among the archetypes (Table~S2). The first two are each approximately twice the citywide mean, while the dining-and-beverage share is similar to that of Archetype C. Activity facility density (148.6), land price (15.42), and commercial area share (0.163) are also above average, ranking second only to Archetype C. Features associated with resident-oriented demand show the opposite pattern. Archetype A has the lowest residential area share (0.248) and a below-average everyday retail share (0.104). Together, these patterns suggest that Archetype A neighborhoods are oriented toward leisure, dining, and destination shopping likely to attract consumers from outside the neighborhood, rather than toward meeting local residents' everyday needs.

\begin{figure}[pos=p]
    \centering
    \includegraphics[width=\textwidth, height=0.72\textheight, keepaspectratio]{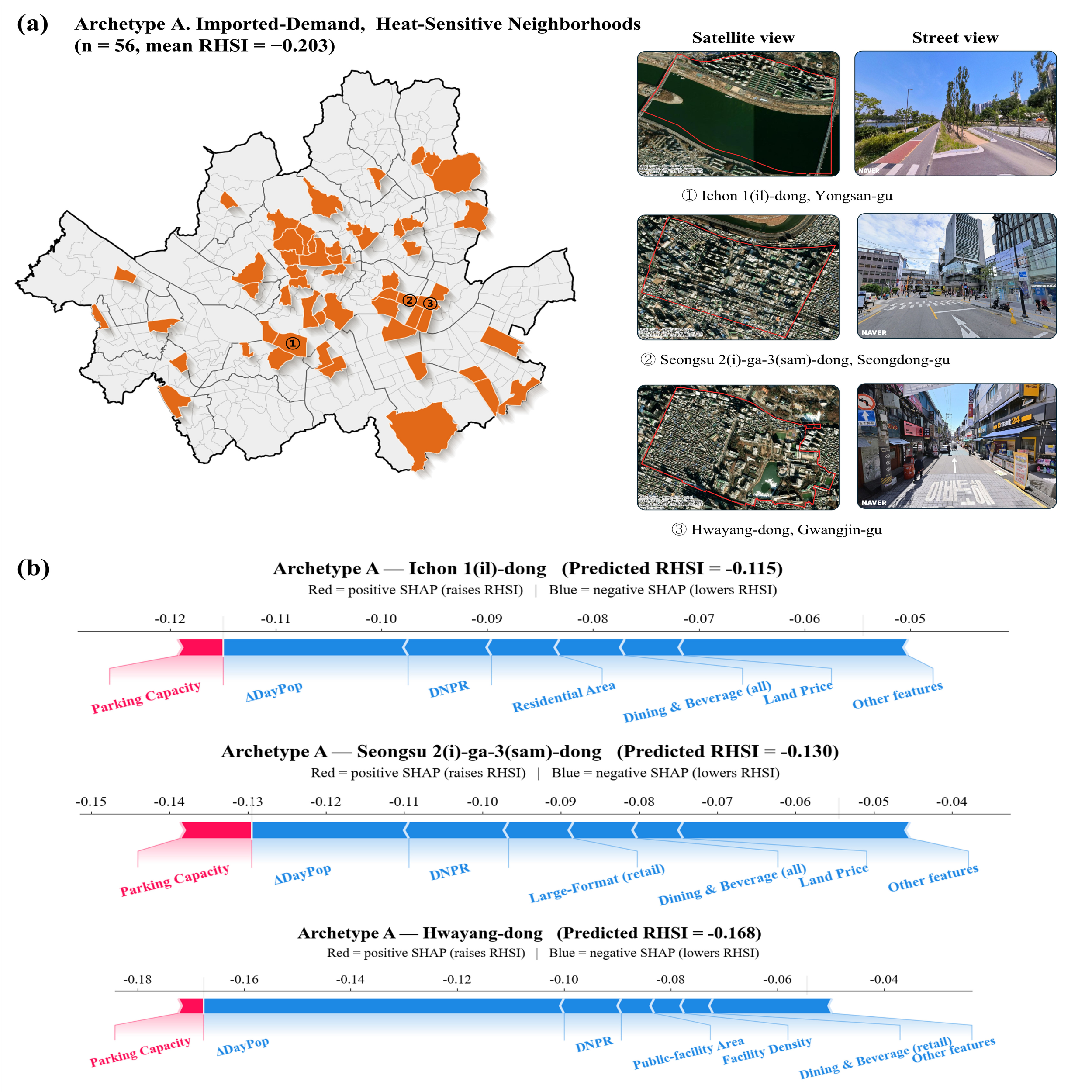}
    \caption{Spatial distribution and representative neighborhoods of Archetype A (Imported-Demand, Heat-Sensitive Neighborhoods; $n = 56$, mean RHSI $= -0.203$). (a) Neighborhoods in Archetype A and satellite and street-level views of the three representative neighborhoods nearest the archetype centroid. (b) TreeSHAP force plots for the representative neighborhoods. Red raises and blue lowers the predicted RHSI. Satellite imagery: Esri. Street views: NAVER.}
    \label{fig:archetype_a}
\end{figure}

Three representative neighborhoods are Ichon 1-dong (RHSI $= -0.123$), Seongsu 2-ga 3-dong ($-0.186$), and Hwayang-dong ($-0.186$). Ichon 1-dong adjoins a Han River park, Seongsu 2-ga 3-dong contains an office-and-commercial area, and Hwayang-dong includes a commercial area in a university neighborhood (Figure~\ref{fig:archetype_a}a). All three are settings likely to attract visitors from outside the neighborhood. Their force plots reinforce this reading, showing $\Delta$DayPop as a leading negative contribution in all three cases and DNPR as an additional negative contribution (Figure~\ref{fig:archetype_a}b).

\subsubsection{Archetype B: Large-Format Retail Neighborhoods ($n = 15$; mean RHSI $= +0.114$)}

Archetype B is the smallest archetype and the only one with a positive mean RHSI ($+0.114$, Table~S2). In 14 of its 15 neighborhoods, retail spending is higher on extreme heat days than on mild days (Figure~\ref{fig:archetypes}b). These neighborhoods have the least negative $\Delta$DayPop of any archetype ($-0.002$), which corresponds to a decline in daytime population of only about 0.2\% on extreme heat days. Their DNPR (0.963) is close to one, indicating that daytime and nighttime populations are roughly balanced. Archetype D shows a similar $\Delta$DayPop ($-0.003$) but a negative mean RHSI ($-0.029$), so population stability alone does not explain the positive response of Archetype B.

Its retail structure sets it apart from every other archetype (Table~S2). Both large-format retail share (0.502) and overall retail share (0.704) are the highest of any archetype, the former about nine times the citywide mean. Road and parking provision are also high, with the highest transportation area share (0.165) and the second-highest parking capacity (12,999) after Archetype C. In contrast, dining-and-beverage share (0.104) and everyday retail share (0.078) are the lowest of any archetype, and general retail share (0.019) is tied with Archetype D for the lowest. These patterns suggest that Archetype B neighborhoods are characterized by large-format stores with good road access rather than by street-level shops and restaurants.

Its three representative neighborhoods, Sangbong 1-dong (RHSI $= +0.154$), Seongsan 2-dong ($+0.107$), and Deungchon 1-dong ($+0.068$), contain hypermarkets and warehouse stores fronting arterial roads, and their force plots show retail share and large-format retail share (all) as the largest positive contributions, with $\Delta$DayPop as an additional positive one (Figure~S3).

\subsubsection{Archetype C: Mixed-Commercial Neighborhoods ($n = 155$; mean RHSI $= -0.049$)}

Archetype C is the second-largest archetype, with a mean RHSI ($-0.049$) close to the citywide mean (Table~S2). Its neighborhoods have the second-highest DNPR after Archetype A (1.148 vs.\ 1.559), meaning that their daytime population is about 15\% larger than their nighttime population. Yet this daytime population changes little on extreme heat days ($\Delta$DayPop $= -0.010$, about a 1\% decline, against $-0.056$ in Archetype A).

Its land use and retail structure include features associated with both residents and visitors (Table~S2). Residential area share (0.385) and everyday retail share (0.123) are both the second-highest of any archetype. Dining-and-beverage share (0.220) and general retail share (0.067) are also the second-highest, and commercial area share (0.166) and activity facility density (152.6) are the highest. These patterns suggest that Archetype C neighborhoods serve both outside visitors and local residents.

\begin{figure}[pos=p]
    \centering
    \includegraphics[width=\textwidth, height=0.72\textheight, keepaspectratio]{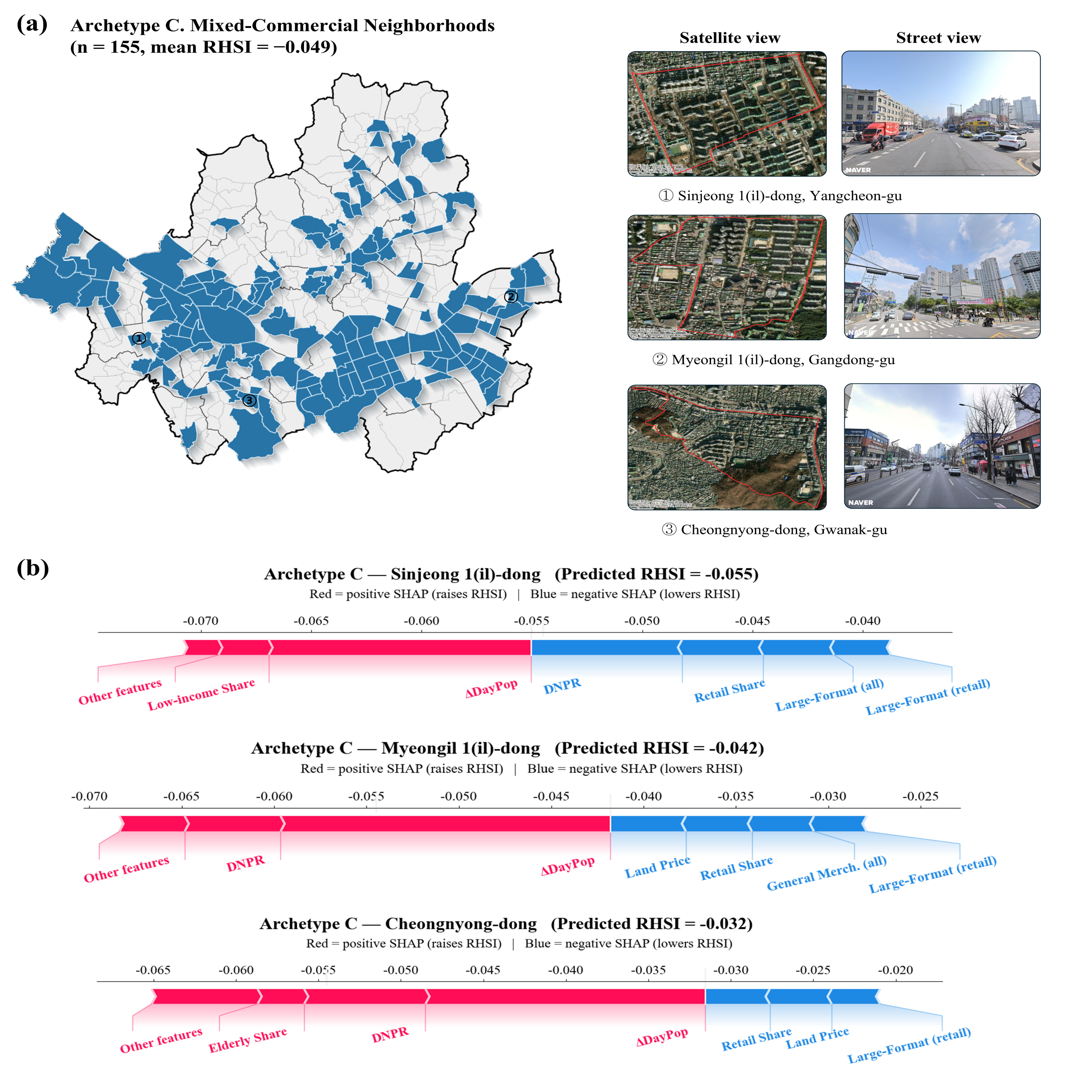}
    \caption{Spatial distribution and representative neighborhoods of Archetype C (Mixed-Commercial Neighborhoods; $n = 155$, mean RHSI $= -0.049$). (a) Neighborhoods in Archetype C and satellite and street-level views of the three representative neighborhoods nearest the archetype centroid. (b) TreeSHAP force plots for the representative neighborhoods. Red raises and blue lowers the predicted RHSI. Satellite imagery: Esri. Street views: NAVER.}
    \label{fig:archetype_c}
\end{figure}

Three representative neighborhoods are Sinjeong 1-dong (RHSI $= -0.059$), Myeongil 1-dong ($-0.005$), and Cheongnyong-dong ($-0.013$). The satellite and street-level views show apartment or residential blocks mixed with shops along main roads, consistent with a setting that serves both residents and visitors (Figure~\ref{fig:archetype_c}a). In the
force plots, $\Delta$DayPop raises predicted RHSI in all three cases (Figure~\ref{fig:archetype_c}b). In this group, retail share and large-format retail share (retail) are below the citywide mean and make negative contributions (Table~S2).

\subsubsection{Archetype D: Embedded-Demand, Residential Neighborhoods ($n = 196$; mean RHSI $= -0.029$)}

Archetype D is the largest archetype, and its mean RHSI ($-0.029$) is the closest to zero among the three archetypes with negative means (Table~S2). Its neighborhoods have the lowest DNPR of any archetype (0.857), meaning that more residents leave during the day than outsiders come in. Their $\Delta$DayPop ($-0.003$) is the second-smallest decline in daytime population on extreme heat days after that of Archetype B. Archetype D therefore has the smallest daytime population relative to its residents and retains most of its daytime population during extreme heat.

Its land use and retail structure center on local residents (Table~S2). Residential area share (0.447), everyday retail share (0.252), and green space share (0.195) are the highest of any archetype, with everyday retail share about 1.4 times the citywide mean. By contrast, these neighborhoods have the fewest features that draw people from outside. Commercial area share (0.084), leisure area share (0.008), large-format retail share (0.030), activity facility density (100.6), and land price (14.99) are all the lowest of any archetype. These patterns suggest that Archetype D neighborhoods rely on nearby residents for daily-needs shopping.

Its three representative neighborhoods, Gocheok 2-dong (RHSI $= -0.042$), Dapsimni 2-dong ($-0.009$), and Junggok 1-dong ($-0.046$), consist of low-rise residential streets lined with everyday shops, and their force plots show $\Delta$DayPop and DNPR raising predicted RHSI while retail share and large-format retail share offset part of this rise (Figure~S4).

\subsection{Demand Profiles and Heat Response across Archetypes}
\label{subsec:contrasting_demand}

Across Archetypes A, C, and D, retail losses on extreme heat days are largest where DNPR is highest and the daytime population declines most during extreme heat. From A to C to D, DNPR falls (1.559, 1.148, 0.857), the decline in daytime population on extreme heat days becomes smaller ($\Delta$DayPop $= -0.056$, $-0.010$, $-0.003$), and mean RHSI moves closer to zero ($-0.203$, $-0.049$, $-0.029$, Table~S2). The two ends of this order differ clearly in DNPR ($d = +1.17$), $\Delta$DayPop ($d = -1.37$), and RHSI ($d = -2.83$, Table~S3). Archetypes A and C both have a daytime population larger than their nighttime population. Only A loses much of this daytime population on extreme heat days, and only A shows large retail losses.

Retail structure plays a narrower role. We describe this role by contrasting large-format and everyday retail. Among store types, large-format retail has its strongest association with RHSI in Archetype B. Its mean contribution in B ($+0.044$) is the largest positive value of any feature in any archetype (Table~S4). Spending in B rises even though its daytime population changes little. In contrast, everyday retail share has a global importance of only 0.0017 and ranks in the bottom third of the 25 features (Table~S4). Its correlation with RHSI is also weak across all neighborhoods (Pearson $r = +0.110$, Spearman $\rho = +0.118$) and changes sign within archetypes (Spearman A $-0.27$, B $+0.09$, C $-0.14$, D $+0.01$). High everyday retail share instead appears together with a low DNPR and a high residential area share (Table~S2).

\section{Discussion}
\label{sec:discussion}
\subsection{Card Transactions as a Sensor for Monitoring Heat Effects on Local Economies}
\label{subsec:monitoring_contribution}

Retail spending in Seoul was lower on extreme heat days than on mild days in most neighborhoods but higher in about one in five (Figure~\ref{fig:hsi_distribution}). In a citywide total, these opposite responses would offset each other. By measuring these differences for each neighborhood, RHSI adds an economic dimension to heat assessments that rely mainly on temperature and health outcomes (Section~\ref{subsec:rw_heat_assessment}). The main contribution of this study is to show that credit-card transactions can be used to monitor how heat affects the economy of a city. Card transactions are recorded wherever and whenever people pay by card. They therefore cover all 422 neighborhoods every day without dedicated surveys or field collection. Recent studies have used card records to examine heat effects across cities and within commercial clusters \citep{lai2022adaptation, sun2026weather, yu2026consumer}, but not in every neighborhood of a city. In this study, we converted these records into a neighborhood-level index, related the index to urban and population characteristics, and grouped neighborhoods into archetypes to identify where closer assessment may be most useful. As records accumulate, the same procedure could be repeated each heat season to identify neighborhoods where spending falls sharply year after year.

\subsection{Imported Demand versus Embedded Demand}
\label{subsec:imported_embedded}

The archetypes also help explain why neighborhoods differ in their response to heat. The four archetypes were identified from SHAP attributions rather than from land-use categories or retail center types. Because the same attributions were used to form the groups, differences in RHSI between archetypes partly reflect the clustering itself. We treat these differences as patterns to be explained rather than as independent evidence (Section~\ref{subsec:limitations}).

Across all 422 neighborhoods, RHSI is lower where DNPR is higher (Spearman $\rho = -0.28$). The archetypes with negative mean RHSI follow the same order. From A through C to D, DNPR falls, the decline in daytime population on extreme heat days becomes smaller, and mean RHSI moves toward zero (Section~\ref{subsec:contrasting_demand}). We interpret this gradient through the distinction between imported and embedded demand (Section~\ref{subsec:retail_geography}). Imported demand comes from commuters and visitors. These people can postpone, shorten, or redirect their trips on hot days. Embedded demand comes from residents who meet routine needs close to home and depend less on travel. Because card records do not show where consumers live, both terms describe inferred demand structures.

Archetype A (Imported-Demand, Heat-Sensitive Neighborhoods) is closest to the imported-demand profile. Its daytime population is about one and a half times its nighttime population (DNPR $= 1.559$). This ratio is the highest of the four archetypes. Its daytime population also falls the most on extreme heat days. Mean RHSI in A is the lowest of any archetype ($-0.203$). These patterns are consistent with retail activity that depends on people who travel into the neighborhood and who may choose not to come when it is hot. This interpretation is in line with evidence that people spend less time on outdoor leisure on hot days \citep{graffzivin2014}.

Archetype D (Embedded-Demand, Residential Neighborhoods) is closest to the embedded-demand profile. Its daytime population is smaller than its nighttime population (DNPR $= 0.857$) and barely changes on extreme heat days. D also has the highest residential area share and the highest everyday retail share of any archetype (Table~S2). Retail activity in these neighborhoods appears to rely mainly on residents buying everyday goods near home. The small change in daytime population suggests that most of these residents stay in the neighborhood on extreme heat days. Mean RHSI in D is accordingly close to zero ($-0.029$).

We interpret everyday retail share as an indicator of demand from residents, not as a factor that determines heat sensitivity. The difference in RHSI between A and D is more closely associated with population dynamics than with the presence of everyday stores (Section~\ref{subsec:contrasting_demand}). The contrast between the two archetypes lies less in whether a neighborhood is commercial or residential than in how its daytime population is composed and how it changes on extreme heat days.

\subsection{Differences in Heat Sensitivity among Commercial Neighborhoods}
\label{subsec:commercial_neighborhoods}

The distinction between imported and embedded demand also applies among commercial neighborhoods. Archetypes A and C (Mixed-Commercial Neighborhoods) both have more people present during the day than at night (DNPR above one). Their commercial area shares are almost the same (0.163 and 0.166). Their retail shares and the shares of retail spending on dining and beverages are also similar (Table~S2). Yet mean RHSI is $-0.203$ in A and only $-0.049$ in C. A classification that separates commercial from residential neighborhoods would place A and C in the same group and would miss this difference.

The two archetypes differ more clearly in population dynamics than in land use. DNPR in C (1.148) is lower than in A. C therefore appears to rely less on people who come from outside the neighborhood. The daytime population of C also changes little on extreme heat days. The decline in A is more than five times larger (Table~S2). The residential area share of C lies between those of A and D. We thus interpret C as a mixed neighborhood type in which residents account for part of retail demand alongside people from outside.

This reading is consistent with the global SHAP importances. In the fitted model, $\Delta$DayPop and DNPR are the two most important features (Table~\ref{tab:shap_importance}). Commercial area share has the lowest global importance of all 25 features (0.0008, Table~S4).

Archetype C shows that commercial neighborhoods do not divide cleanly into heat-sensitive and heat-insensitive groups. Their heat sensitivity instead appears to change gradually with DNPR and with the decline in daytime population on extreme heat days.

\subsection{The Large-Format Retail Exception}
\label{subsec:large_format_exception}

The distinction between imported and embedded demand does not account for Archetype B (Large-Format Retail Neighborhoods). Its daytime and nighttime populations are roughly balanced (DNPR $= 0.963$). Its daytime population barely changes on extreme heat days. Yet B is the only archetype with a positive mean RHSI, and spending was higher on extreme heat days than on mild days in 14 of its 15 neighborhoods (Section~\ref{subsec:archetypes_results}).

B differs from the other archetypes mainly in retail format. Large-format stores account for 0.710 of retail spending in B, compared with 0.054 to 0.105 in the other archetypes (Table~S2). In the model, large-format retail share (all) makes the largest positive mean contribution of any feature in any archetype (Table~S4).

We consider three possible explanations. First, large stores provide air-conditioned indoor space where shoppers can buy many items in one trip. On hot days, shoppers may move some purchases from street-level shops to these stores. Prior work shows that enclosed retail formats are less affected by unfavorable weather \citep{tran2023sellin}. Second, B has the highest transportation area share of any archetype and parking capacity above the citywide mean (Table~S2). Shoppers who drive to these stores may spend little time outdoors during the trip. Third, people who give up outdoor leisure on hot days may spend part of that time shopping indoors. This is consistent with evidence that people shift time from outdoor to indoor activities in hot weather \citep{graffzivin2014}. Although B contains only 15 neighborhoods, it shows that retail format can be associated with heat sensitivity in addition to demand structure.

\subsection{Implications for Heat Adaptation Policy}
\label{subsec:policy}

Heat risk assessments in Seoul have focused on the health of residents \citep{janicke2019seoul, yoo2023diurnal, choi2026heatrisk}, and RHSI can add information on local retail activity that these assessments do not capture. The two measures describe different things. Health risk concerns harm to people, whereas RHSI describes a short-term change in spending at local businesses, and a neighborhood can rank high on one and low on the other. Planners could therefore map the two side by side rather than combine them, to find neighborhoods where high health risk and large spending declines coincide and neighborhoods where only one of the two appears. Archetype D illustrates this difference. Its shares of elderly (0.201) and low-income residents (0.049) exceed the citywide means (0.183 and 0.040, Table~S2), yet its mean RHSI is close to zero ($-0.029$).

We suggest that cities group commercial areas by the source of their demand rather than by land use alone. Archetypes A and C have similar shares of commercial area. But Archetype A has a higher DNPR and a larger decline in daytime population, and its spending fell much more on extreme heat days (Section~\ref{subsec:commercial_neighborhoods}). The effects of heat adaptation measures also depend on local conditions \citep{liu2026context}. We therefore discuss possible measures for each archetype separately.

Neighborhoods in Archetype A have the largest daytime population relative to their residents, and this daytime population falls most on extreme heat days. Within this archetype, spending fell most where the daytime population declined. Heat makes walking routes feel longer and makes it harder to reach public transport on foot \citep{basu2024hot}. Street trees can substantially reduce heat stress for pedestrians \citep{zhang2025optimizing}. Shading the walk from transit stations to commercial streets could therefore help keep daytime visitors. A second option is to make use of the evening. On extreme heat days, card spending falls most in the afternoon and partly recovers in the evening \citep{seijas2026}. Merchants and cities could extend evening opening hours so that visitors can shop after the hottest part of the day.

Archetype D appears to rely mainly on demand from residents. Spending in these neighborhoods changed little on extreme heat days. Residents appear to keep shopping near home even in the heat. With everyday shops within walking distance, they can meet daily needs without long trips. Cities could therefore include these shops in heat planning for residential areas.

In Archetype B, spending rose in neighborhoods where large-format stores dominate. Shopping centers often serve as informal cooling places. Visitors also stay longer in them during heat events \citep{derakhshan2023}. People without home cooling can also use air-conditioned commercial spaces to escape the heat \citep{fraser2017household}. But part of the rise in spending may come at the expense of small street-level shops elsewhere. Heat may therefore shift spending between neighborhoods as well as reduce it. Comparing RHSI each summer between large-store neighborhoods and nearby commercial streets could indicate whether such shifts occur.

\subsection{Limitations and Future Research}
\label{subsec:limitations}
This study has several limitations, and each suggests a direction for future research.
First, we analyzed a single year of data from Seoul. We therefore cannot confirm that the spatial patterns and archetypes we found hold in other years or in other cities. Multi-year transaction records would show whether differences in RHSI across neighborhoods remain stable over time. Such records would also show whether the positive RHSI of Archetype B recurs. Comparing the same neighborhoods in the same calendar periods of hotter and cooler years could help separate responses to heat from ordinary seasonal variation. Applying the same procedure to other cities would show whether the relationships we found are specific to Seoul.

Second, the archetypes were derived from SHAP attribution profiles rather than from independently observed behavior. Differences in RHSI across archetypes are therefore partly built into the classification and do not independently validate the groups. In addition, DNPR and $\Delta$DayPop change together across the archetypes. We therefore cannot separate their associations with RHSI at the archetype level. The archetypes should be understood as an exploratory way of grouping neighborhoods with similar combinations of urban characteristics. They do not provide evidence of causal mechanisms.

Third, credit-card transactions are recorded at the location of the merchant and do not identify where consumers live. RHSI captures changes in spending within each neighborhood. The distinction between imported and embedded demand, however, is inferred from daytime population and land use. This distinction therefore remains a plausible explanation rather than a tested mechanism. Lower spending in one neighborhood also does not necessarily mean lower spending across the city. Purchases may shift to other neighborhoods, to cooler hours, to other days, or to online channels. The higher spending in Archetype B may partly reflect such a shift. Future research could combine transaction records with origin--destination mobility data, hourly spending patterns, and store-level information to examine these shifts directly.

Finally, the predictive model explains only a moderate share of the variation in RHSI (Table~\ref{tab:model_performance}). SHAP values describe associations within the fitted model and do not represent causal effects. Heat exposure is also represented by a binary daily indicator based on apparent temperature. This indicator does not capture differences in heat intensity, heat duration, or local thermal conditions within each neighborhood. More detailed exposure measures such as land surface temperature could improve how heat exposure is represented at the neighborhood level.

\section{Conclusion}
\label{sec:conclusion}
This study examined how retail spending responds to extreme heat across 422 neighborhoods in Seoul using daily credit-card transaction records. Retail spending was lower on extreme heat days than on mild days in about 80\% of neighborhoods and higher in about 20\%, and the size of this difference varied widely across the city. The change in daytime population on extreme heat days and the ratio of daytime to nighttime population were the features most strongly associated with this variation. Four archetypes derived from model attributions showed the largest declines in neighborhoods whose large daytime populations fall on extreme heat days, small declines in residential neighborhoods, and higher spending in neighborhoods dominated by large-format stores. These patterns are consistent with a demand-structure interpretation in which retail activity that depends on imported demand responds more strongly to heat than activity sustained by embedded local demand.

The main contribution of this study is to show that routinely generated transaction records can be used to measure how local economic activity responds to heat. Neighborhood-scale heat assessments have focused on temperature and health outcomes, and a retail measure such as RHSI adds an economic dimension that these assessments do not capture. Cities could use RHSI together with assessments of heat-related health risk to decide where to examine and support local businesses during extreme heat periods.

These findings rest on a single year of data, and consumer origins were inferred rather than observed. Multi-year records and origin--destination transaction data would allow future studies to test whether these patterns persist and whether lower spending reflects lost consumption or a shift to other places and times. With such data, transaction records could support routine monitoring of how heat affects local economies across seasons and cities.

\section*{Data Availability}
The aggregated dataset supporting this study is openly available on Zenodo at \url{https://doi.org/10.5281/zenodo.20747543}. It contains neighborhood boundaries, neighborhood features, daily weather, and RHSI (Section~S2 of the Supplementary Material). The underlying daily credit-card transaction records were provided by the Seoul AI Foundation and the Seoul Metropolitan Government under a data-use agreement, and individual-level, merchant-level, and raw transaction records cannot be shared.

\section*{Acknowledgments}
This research was supported by the National Research Foundation of Korea (NRF) grant funded by the Korea government (MSIT) (No. RS-2025-00517342, RS-2022-NR068758). This research was also supported by KAIST Urban AI Institute (KUAI) of Korea Advanced Institute of Science and Technology (KAIST). The daily credit-card transaction data used in this study were provided through a collaboration with the Seoul AI Foundation.

\section*{CRediT authorship contribution statement}
\textbf{Namwoo Kim:} Formal analysis, Investigation, Methodology, Software, Validation, Visualization, Writing -- original draft, Writing -- review \& editing.
\textbf{Keonhee Jang:} Data curation, Formal analysis, Investigation, Methodology, Software, Validation, Visualization, Writing -- original draft, Writing -- review \& editing.
\textbf{Yixin Zhang:} Investigation, Visualization.
\textbf{Minwoo Jeong:} Data curation, Formal analysis.
\textbf{Juneyoung Ro:} Data curation, Formal analysis.
\textbf{Youngjun Park:} Investigation, Resources.
\textbf{Seokwoo Yun:} Data curation, Formal analysis, Software.
\textbf{Seoltae Ko:} Resources.
\textbf{Yoonjin Yoon:} Conceptualization, Funding acquisition, Methodology, Project administration, Resources, Supervision, Writing -- original draft, Writing -- review \& editing.

\section*{Declaration of competing interest}
The authors declare that they have no known competing financial interests or personal relationships that could have appeared to influence the work reported in this paper.

\section*{Declaration of generative AI and AI-assisted technologies in the manuscript preparation process}
During the preparation of this work the authors used Claude (Anthropic) to improve the language and readability of the manuscript. After using this tool, the authors reviewed and edited the content as needed and take full responsibility for the content of the published article.

\bibliographystyle{elsarticle-num}
\bibliography{references}

\clearpage
\setcounter{section}{0}
\renewcommand{\thesection}{S\arabic{section}}
\renewcommand{\theHsection}{S\arabic{section}}
\renewcommand{\theHtable}{S\arabic{table}}
\renewcommand{\theHfigure}{S\arabic{figure}}
\begin{center}
{\LARGE Supplementary Material\par}
\end{center}
\vspace{1em}
\section{Supplementary Tables and Figures}
\setcounter{table}{0}
\renewcommand{\thetable}{S\arabic{table}}
\setcounter{figure}{0}
\renewcommand{\thefigure}{S\arabic{figure}}

\begin{table}[pos=H]
\centering
\caption{Extreme heat days and mild days used to construct RHSI. Day counts are computed for each neighborhood and summarized across the 422 neighborhoods. Public holidays are excluded from both sets, and rainy days are excluded from the mild-day set.}
\label{tab:day_summary}
\footnotesize
\begin{tabular}{lcc}
\toprule
 & Extreme heat days & Mild days \\
\midrule
Days per neighborhood, mean (min--max) & 26.5 (16--44) & 79.2 (72--85) \\
Distinct calendar dates & 46 & 101 \\
Date range & June 19 to September 19 & February 14 to November 15 \\
Weekend share (\%) & 28.6 & 28.5 \\
\bottomrule
\end{tabular}
\end{table}

\begin{table}[pos=H]
\centering
\caption{Archetype means of RHSI and all 25 urban structure features, with citywide means for comparison. Variable definitions follow Table~2.}
\label{tab:archetype_summary_full}
\footnotesize
\setlength{\tabcolsep}{4pt}
\renewcommand{\arraystretch}{0.92}
\resizebox{\textwidth}{!}{%
\begin{tabular}{l c c c c c}
\toprule
Variable & \makecell{A: Imported-Demand, \\Heat-Sensitive\\($n = 56$)} & \makecell{B: Large-Format\\Retail\\($n = 15$)} & \makecell{C: Mixed-\\Commercial\\($n = 155$)} & \makecell{D: Embedded-Demand,\\Residential\\($n = 196$)} & \makecell{Citywide\\($n = 422$)} \\
\midrule
\multicolumn{6}{l}{\textit{Outcome}} \\
\quad RHSI & $-0.203$ & $+0.114$ & $-0.049$ & $-0.029$ & $-0.055$ \\
\midrule
\multicolumn{6}{l}{\textit{Population dynamics}} \\
\quad DNPR & 1.559 & 0.963 & 1.148 & 0.857 & 1.061 \\
\quad $\Delta$DayPop & $-0.056$ & $-0.002$ & $-0.010$ & $-0.003$ & $-0.013$ \\
\midrule
\multicolumn{6}{l}{\textit{Demographics}} \\
\quad Elderly share & 0.175 & 0.180 & 0.162 & 0.201 & 0.183 \\
\quad Low-income share & 0.037 & 0.055 & 0.029 & 0.049 & 0.040 \\
\midrule
\multicolumn{6}{l}{\textit{Retail structure}} \\
\quad Retail share & 0.486 & 0.704 & 0.454 & 0.507 & 0.492 \\
\quad Dining-and-beverage share (all) & 0.226 & 0.104 & 0.220 & 0.205 & 0.210 \\
\quad Everyday retail share (all) & 0.104 & 0.078 & 0.123 & 0.252 & 0.179 \\
\quad General retail share (all) & 0.094 & 0.019 & 0.067 & 0.019 & 0.047 \\
\quad Large-format retail share (all) & 0.061 & 0.502 & 0.044 & 0.030 & 0.056 \\
\quad Dining-and-beverage share (retail) & 0.497 & 0.152 & 0.504 & 0.415 & 0.450 \\
\quad Everyday retail share (retail) & 0.229 & 0.113 & 0.285 & 0.492 & 0.368 \\
\quad General retail share (retail) & 0.169 & 0.025 & 0.127 & 0.039 & 0.088 \\
\quad Large-format retail share (retail) & 0.105 & 0.710 & 0.084 & 0.054 & 0.095 \\
\midrule
\multicolumn{6}{l}{\textit{Land use}} \\
\quad Residential area share & 0.248 & 0.351 & 0.385 & 0.447 & 0.394 \\
\quad Commercial area share & 0.163 & 0.131 & 0.166 & 0.084 & 0.126 \\
\quad Leisure area share & 0.023 & 0.013 & 0.010 & 0.008 & 0.011 \\
\quad Transportation area share & 0.146 & 0.165 & 0.151 & 0.104 & 0.129 \\
\quad Public facility area share & 0.060 & 0.038 & 0.040 & 0.038 & 0.042 \\
\quad Green space share & 0.144 & 0.100 & 0.079 & 0.195 & 0.142 \\
\midrule
\multicolumn{6}{l}{\textit{Built environment}} \\
\quad Activity facility density & 148.6 & 115.9 & 152.6 & 100.6 & 126.6 \\
\quad Aged housing share & 0.811 & 0.782 & 0.758 & 0.799 & 0.785 \\
\quad Land price & 15.42 & 15.11 & 15.46 & 14.99 & 15.22 \\
\midrule
\multicolumn{6}{l}{\textit{Mobility and accessibility}} \\
\quad Subway access coverage & 0.464 & 0.511 & 0.530 & 0.357 & 0.440 \\
\quad Bus stop density & 21.180 & 21.628 & 25.346 & 24.867 & 24.439 \\
\quad Parking capacity & 11,669 & 12,999 & 13,613 & 7,801 & 10,634 \\
\bottomrule
\end{tabular}}
\end{table}

\begin{table}[pos=H]
\centering
\caption{Pairwise differences between archetypes, expressed as Cohen's $d$ (first minus second archetype). Because the archetypes were formed from model attributions, these values are descriptive and are not tests of group differences.}
\label{tab:cohen_pairwise}
\scriptsize
\setlength{\tabcolsep}{3pt}
\renewcommand{\arraystretch}{1.0}
\begin{adjustbox}{max width=\textwidth, max totalheight=0.75\textheight}
\begin{tabular}{lcccccc}
\toprule
 & A–B & A–C & A–D & B–C & B–D & C–D \\
\midrule
RHSI & $-3.40$ & $-2.40$ & $-2.83$ & $+2.63$ & $+2.43$ & $-0.37$ \\
DNPR & $+0.64$ & $+0.63$ & $+1.17$ & $-0.44$ & $+0.27$ & $+0.70$ \\
$\Delta$DayPop & $-0.94$ & $-1.00$ & $-1.37$ & $+0.22$ & $+0.03$ & $-0.22$ \\
Elderly share & $-0.12$ & $+0.37$ & $-0.76$ & $+0.54$ & $-0.62$ & $-1.24$ \\
Low-income share & $-0.46$ & $+0.31$ & $-0.39$ & $+1.08$ & $+0.19$ & $-0.77$ \\
Retail share & $-1.34$ & $+0.19$ & $-0.15$ & $+1.57$ & $+1.48$ & $-0.36$ \\
Dining-and-beverage share (all) & $+1.11$ & $+0.06$ & $+0.23$ & $-1.15$ & $-1.22$ & $+0.16$ \\
Everyday retail share (all) & $+0.33$ & $-0.23$ & $-1.31$ & $-0.59$ & $-1.51$ & $-1.25$ \\
General retail share (all) & $+0.53$ & $+0.20$ & $+0.94$ & $-0.41$ & $-0.01$ & $+0.57$ \\
Large-format retail share (all) & $-3.39$ & $+0.18$ & $+0.35$ & $+5.13$ & $+6.02$ & $+0.17$ \\
Dining-and-beverage share (retail) & $+1.79$ & $-0.04$ & $+0.50$ & $-2.06$ & $-1.86$ & $+0.56$ \\
Everyday retail share (retail) & $+0.79$ & $-0.37$ & $-1.61$ & $-1.20$ & $-2.39$ & $-1.31$ \\
General retail share (retail) & $+0.70$ & $+0.22$ & $+1.07$ & $-0.58$ & $-0.22$ & $+0.67$ \\
Large-format retail share (retail) & $-3.16$ & $+0.13$ & $+0.36$ & $+4.42$ & $+5.50$ & $+0.23$ \\
Residential area share & $-0.72$ & $-0.86$ & $-1.11$ & $-0.20$ & $-0.51$ & $-0.34$ \\
Commercial area share & $+0.22$ & $-0.02$ & $+0.87$ & $-0.30$ & $+0.63$ & $+0.92$ \\
Leisure area share & $+0.44$ & $+0.73$ & $+0.96$ & $+0.17$ & $+0.38$ & $+0.17$ \\
Transportation area share & $-0.26$ & $-0.09$ & $+0.68$ & $+0.27$ & $+1.05$ & $+0.87$ \\
Public facility area share & $+0.44$ & $+0.57$ & $+0.64$ & $-0.08$ & $-0.02$ & $+0.06$ \\
Green space share & $+0.22$ & $+0.42$ & $-0.25$ & $+0.15$ & $-0.46$ & $-0.65$ \\
Activity facility density & $+0.42$ & $-0.05$ & $+0.80$ & $-0.52$ & $+0.30$ & $+0.85$ \\
Aged housing share & $+0.14$ & $+0.31$ & $+0.07$ & $+0.16$ & $-0.12$ & $-0.28$ \\
Land price & $+0.65$ & $-0.08$ & $+1.24$ & $-0.73$ & $+0.37$ & $+1.19$ \\
Subway access coverage & $-0.17$ & $-0.25$ & $+0.36$ & $-0.07$ & $+0.52$ & $+0.63$ \\
Bus stop density & $-0.04$ & $-0.34$ & $-0.28$ & $-0.31$ & $-0.24$ & $+0.04$ \\
Parking capacity & $-0.13$ & $-0.22$ & $+0.62$ & $-0.07$ & $+1.17$ & $+0.93$ \\
\bottomrule
\end{tabular}
\end{adjustbox}
\end{table}

\begin{table}[pos=H]
\centering
\caption{Mean SHAP contribution of each feature by archetype. Positive values raise and negative values lower the predicted RHSI. Global importance is the mean absolute SHAP value across all 422 neighborhoods, as in Table~4.}
\label{tab:shap_profile}
\footnotesize
\setlength{\tabcolsep}{4pt}
\renewcommand{\arraystretch}{0.92}
\resizebox{\textwidth}{!}{%
\begin{tabular}{l c c c c c}
\toprule
Variable & \makecell{Global\\importance} & \makecell{A: Imported-Demand,\\Heat-Sensitive} & \makecell{B: Large-Format\\Retail} & \makecell{C: Mixed-\\Commercial} & \makecell{D: Embedded-Demand,\\Residential} \\
\midrule
\multicolumn{6}{l}{\textit{Population dynamics}} \\
\quad DNPR & 0.0081 & $-0.0110$ & $+0.0015$ & $-0.0036$ & $+0.0062$ \\
\quad $\Delta$DayPop & 0.0227 & $-0.0440$ & $+0.0133$ & $+0.0026$ & $+0.0087$ \\
\midrule
\multicolumn{6}{l}{\textit{Demographics}} \\
\quad Elderly share & 0.0020 & $-0.0004$ & $+0.0015$ & $+0.0012$ & $-0.0011$ \\
\quad Low-income share & 0.0026 & $-0.0029$ & $+0.0007$ & $+0.0012$ & $+0.0001$ \\
\midrule
\multicolumn{6}{l}{\textit{Retail structure}} \\
\quad Retail share & 0.0068 & $-0.0016$ & $+0.0276$ & $-0.0008$ & $-0.0008$ \\
\quad Dining-and-beverage share (all) & 0.0053 & $-0.0031$ & $+0.0079$ & $-0.0006$ & $+0.0006$ \\
\quad Everyday retail share (all) & 0.0017 & $-0.0026$ & $+0.0001$ & $+0.0002$ & $+0.0008$ \\
\quad General retail share (all) & 0.0037 & $-0.0032$ & $+0.0033$ & $-0.0005$ & $+0.0012$ \\
\quad Large-format retail share (all) & 0.0046 & $-0.0017$ & $+0.0438$ & $-0.0012$ & $-0.0021$ \\
\quad Dining-and-beverage share (retail) & 0.0028 & $-0.0018$ & $+0.0079$ & $-0.0005$ & $+0.0005$ \\
\quad Everyday retail share (retail) & 0.0012 & $-0.0006$ & $+0.0057$ & $+0.0005$ & $-0.0003$ \\
\quad General retail share (retail) & 0.0028 & $-0.0037$ & $+0.0051$ & $-0.0011$ & $+0.0017$ \\
\quad Large-format retail share (retail) & 0.0042 & $-0.0026$ & $+0.0259$ & $-0.0006$ & $-0.0014$ \\
\midrule
\multicolumn{6}{l}{\textit{Land use}} \\
\quad Residential area share & 0.0037 & $-0.0049$ & $-0.0004$ & $+0.0003$ & $+0.0016$ \\
\quad Commercial area share & 0.0008 & $-0.0005$ & $+0.0004$ & $+0.0003$ & $+0.0001$ \\
\quad Leisure area share & 0.0024 & $-0.0036$ & $+0.0007$ & $+0.0004$ & $+0.0007$ \\
\quad Transportation area share & 0.0023 & $-0.0037$ & 0.0000 & $+0.0008$ & $-0.0003$ \\
\quad Public facility area share & 0.0018 & $-0.0034$ & $+0.0014$ & $+0.0004$ & $+0.0002$ \\
\quad Green space share & 0.0011 & $-0.0007$ & $+0.0001$ & $-0.0003$ & $+0.0007$ \\
\midrule
\multicolumn{6}{l}{\textit{Built environment}} \\
\quad Activity facility density & 0.0050 & $-0.0042$ & $+0.0016$ & $-0.0030$ & $+0.0033$ \\
\quad Aged housing share & 0.0016 & $-0.0024$ & $+0.0006$ & $+0.0009$ & 0.0000 \\
\quad Land price & 0.0038 & $-0.0048$ & $+0.0017$ & $-0.0012$ & $+0.0023$ \\
\midrule
\multicolumn{6}{l}{\textit{Mobility and accessibility}} \\
\quad Subway access coverage & 0.0016 & $-0.0008$ & $-0.0002$ & $-0.0004$ & $+0.0005$ \\
\quad Bus stop density & 0.0017 & $-0.0017$ & $+0.0009$ & 0.0000 & $+0.0005$ \\
\quad Parking capacity & 0.0063 & $-0.0084$ & $+0.0031$ & $+0.0044$ & $-0.0012$ \\
\bottomrule
\end{tabular}}
\end{table}

\begin{figure}[pos=H]
\centering
\includegraphics[width=0.6\linewidth]{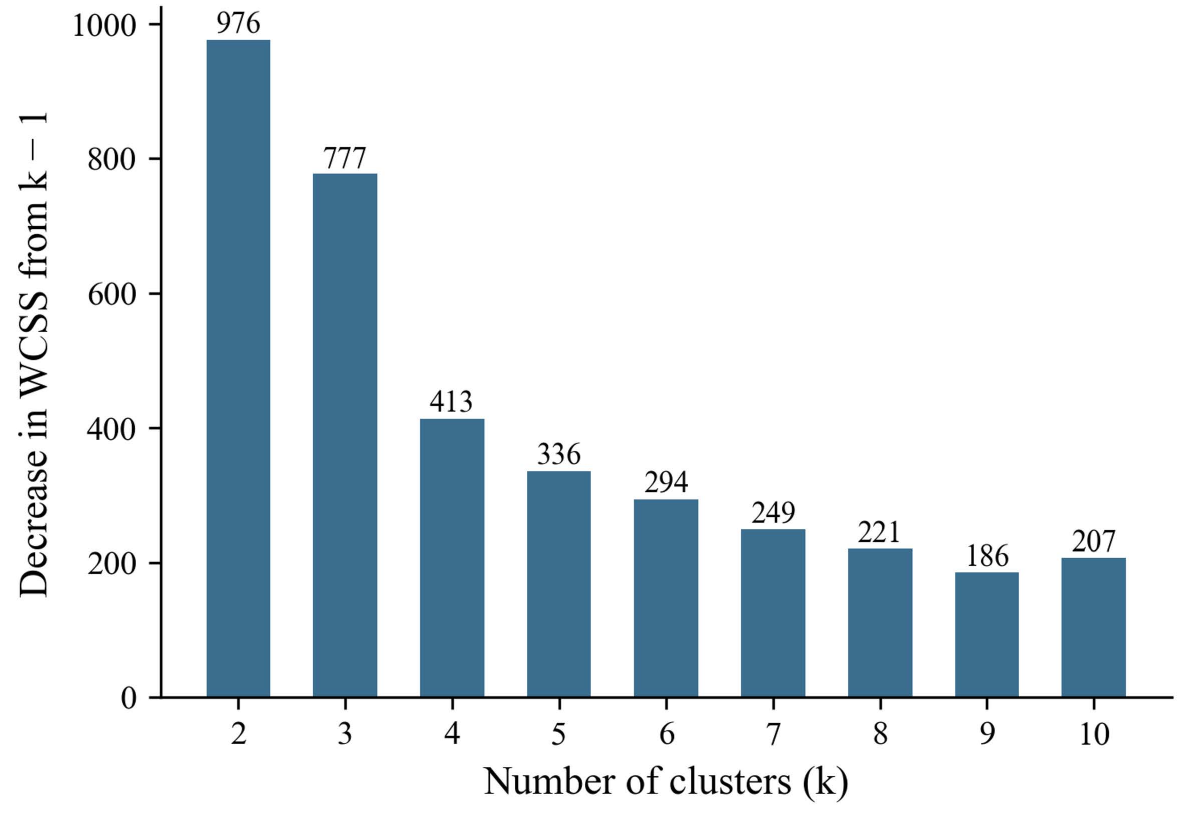}
\caption{Elbow analysis for selecting the number of KMeans clusters. Clustering was applied to the first 10 principal components of the standardized SHAP attribution matrix for \textit{k} = 1 to 10. Each bar shows the decrease in the within-cluster sum of squares (WCSS) when the number of clusters increases from \textit{k} $-$ 1 to \textit{k}. The decrease is large up to \textit{k} = 3 and becomes much smaller from \textit{k} = 4 onward. Section~3.8 explains the choice of \textit{k} = 4.}
\label{fig:elbow}
\end{figure}

\begin{figure}[pos=H]
\centering
\includegraphics[width=\linewidth]{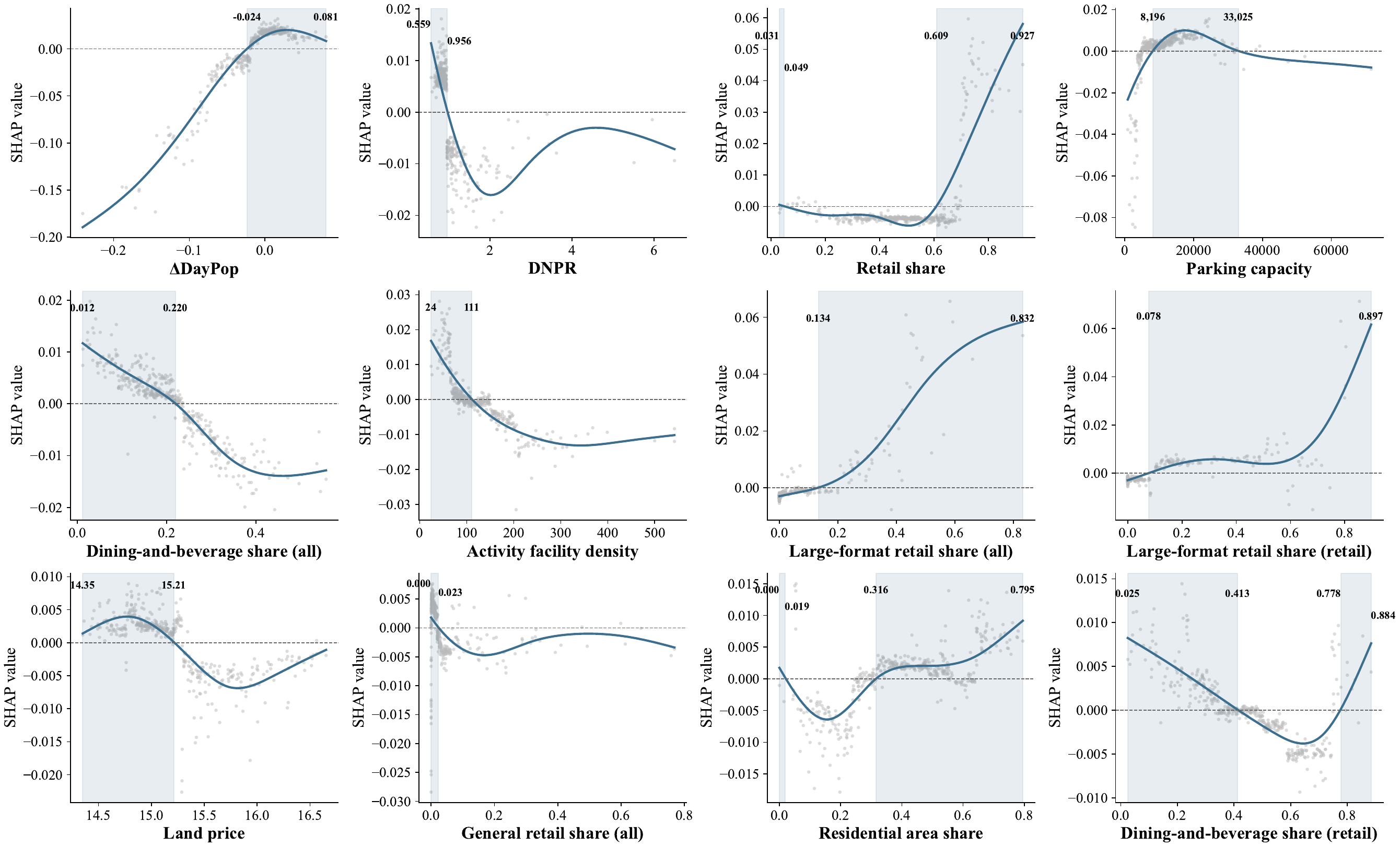}
\caption{SHAP dependence plots for the top 12 features. Gray points show each neighborhood's SHAP contribution against its feature value, and the solid curve is a GAM fit. Shaded bands mark the feature values at which the fitted contribution is positive, with boundaries labeled; positive contributions raise and negative contributions lower the predicted RHSI. The bands are model-based reference intervals rather than validated thresholds and are listed in Table~4.}
\label{fig:dependence}
\end{figure}

\begin{figure}[pos=p]
    \centering
    \includegraphics[width=\textwidth, height=0.72\textheight, keepaspectratio]{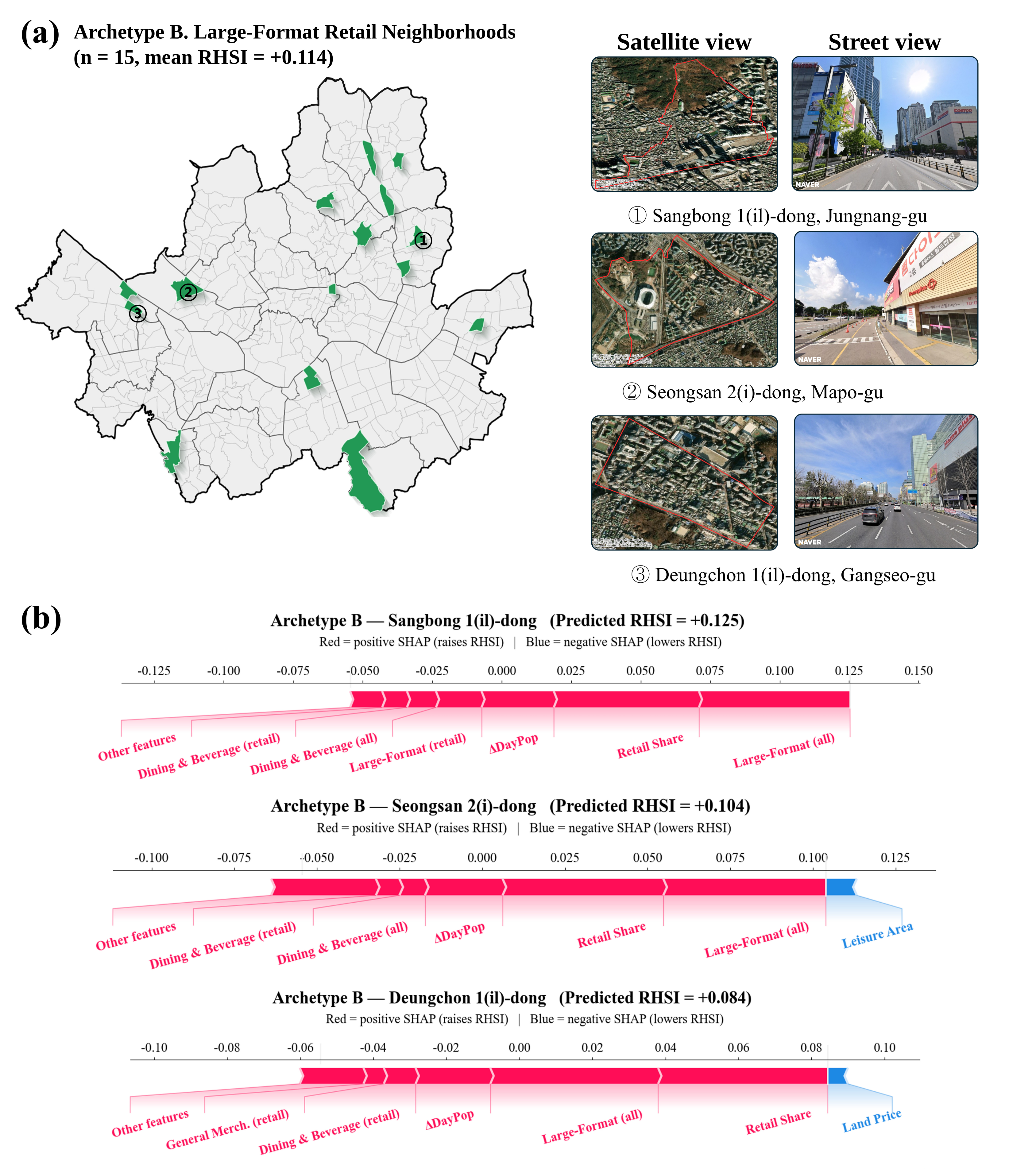}
    \caption{Spatial distribution and representative neighborhoods of Archetype B (Large-Format Retail Neighborhoods; $n = 15$, mean RHSI $= +0.114$). (a) Neighborhoods in Archetype B and satellite and street-level views of the three representative neighborhoods nearest the archetype centroid. (b) TreeSHAP force plots for the representative neighborhoods. Red raises and blue lowers the predicted RHSI. Satellite imagery: Esri. Street views: NAVER.}
    \label{fig:archetype_b}
\end{figure}

\begin{figure}[pos=p]
    \centering
    \includegraphics[width=\textwidth, height=0.72\textheight, keepaspectratio]{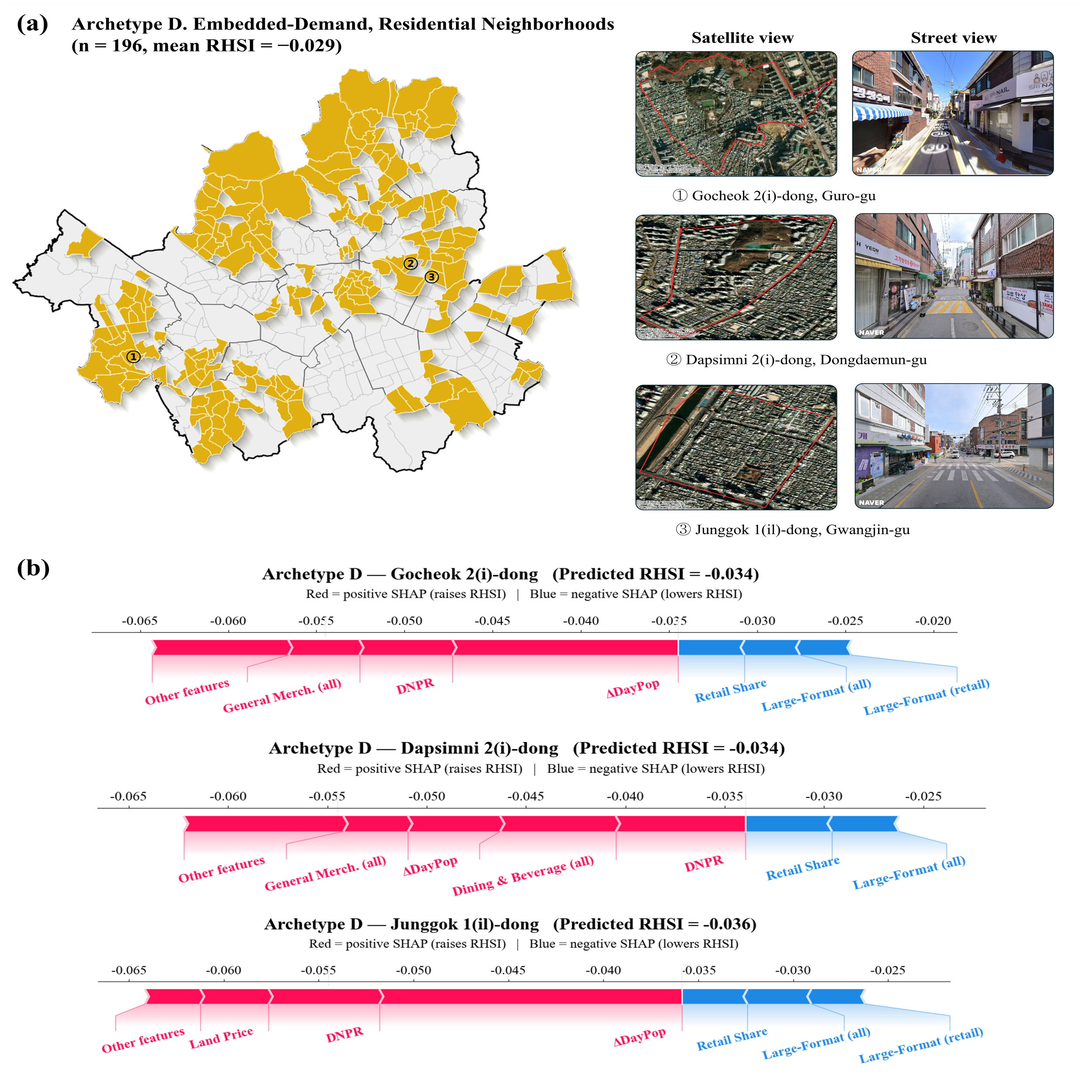}
    \caption{Spatial distribution and representative neighborhoods of Archetype D (Embedded-Demand, Residential Neighborhoods; $n = 196$, mean RHSI $= -0.029$). (a) Neighborhoods in Archetype D and satellite and street-level views of the three representative neighborhoods nearest the archetype centroid. (b) TreeSHAP force plots for the representative neighborhoods. Red raises and blue lowers the predicted RHSI. Satellite imagery: Esri. Street views: NAVER.}
    \label{fig:archetype_d}
\end{figure}

\clearpage
\section{Supplementary Dataset}
\label{appendix:dataset}

The released dataset provides aggregated neighborhood-level indicators and features for analyzing retail heat sensitivity in Seoul. The spatial unit is the neighborhood (\emph{dong}), and the temporal coverage is the 2024 calendar year, with 366 daily observations where applicable. The retail heat sensitivity variables were derived from aggregated transaction records provided by the Seoul AI Foundation. Contextual variables were compiled from the Korea Meteorological Administration, the Seoul Open Data Portal, the Environmental Geographic Information Service (EGIS), the Ministry of Land, Infrastructure and Transport, and Seoul Metro. The released files contain only aggregated neighborhood-level variables and do not include individual-level records, merchant-level records, or raw transaction data.

The dataset consists of five files that can be linked through the common neighborhood identifier \texttt{dong\_code}. The daily weather panel also uses \texttt{date} to identify neighborhood-day observations.

\begin{itemize}
  \item \textbf{\path{RHSI.csv}} is a neighborhood-level file with one record for each neighborhood. It contains RHSI and the number of extreme heat days and mild days used to compute it. RHSI is the log-ratio of average daily retail spending on extreme heat days, with a daily maximum apparent temperature of at least $33^\circ$C, to that on mild days, which are non-rainy days with a daily maximum apparent temperature between $18^\circ$C and $26^\circ$C. Public holidays are excluded from both sets.
  \item \textbf{\path{Urban_Features.csv}} is a neighborhood-level file that contains the 25 neighborhood features used in the modeling analysis, covering population dynamics, demographics, retail structure, land use, built environment, and mobility and accessibility.
  \item \textbf{\path{Daily_Weather.csv}} is a neighborhood-day panel that contains air temperature, apparent temperature, humidity, precipitation, and indicators for extreme heat days, mild days, and public holidays.
  \item \textbf{\path{Administrative_Dong_Geometry.geojson}} contains the neighborhood boundary polygons in EPSG:4326 for spatial joins and mapping.
  \item \textbf{\path{Data_Schema.csv}} documents each variable by source file, data type, unit, missing-value flag, definition, construction method, data source, and interpretation.
\end{itemize}

\end{document}